\documentclass[11pt,a4paper]{article}
\usepackage[T1]{fontenc}
\usepackage{amsmath,amsthm,newtxtext,newtxmath}
\usepackage[scaled=.92]{helvet}
\usepackage[margin=31mm,top=34mm,bottom=28mm,headheight=15pt,headsep=9pt,footskip=30pt]{geometry}
\usepackage{microtype,booktabs,natbib,fancyhdr,xcolor}
\definecolor{ink}{HTML}{163A54}
\usepackage[colorlinks,linkcolor=ink,citecolor=ink,urlcolor=ink,bookmarksnumbered]{hyperref}
\hypersetup{pdfauthor={Marcos Cardozo},pdftitle={Subgame perfect equilibria in finite quitting games},
 pdfsubject={Undiscounted quitting games with independent strategies},
 pdfkeywords={quitting game, subgame perfection, periodic strategies, Brouwer degree}}
\def\PaperAuthors{Marcos Cardozo}
\newcommand{\PaperDate}{16 December 2026}
\newcommand{\ShortTitle}{Subgame perfect equilibria in finite quitting games}
\bibpunct{(}{)}{,}{a}{,}{,}
\newtheorem{theorem}{Theorem}
\newtheorem{corollary}{Corollary}
\newtheorem{proposition}{Proposition}
\newtheorem{lemma}{Lemma}
\newcommand{\eps}{\varepsilon}
\newcommand{\RR}{\mathbb R}

\newcommand{\E}{\mathbb E}
\newcommand{\one}{\mathbf{1}}
\newcommand{\pos}[1]{[#1]_+}
\DeclareMathOperator{\Prob}{Pr}
\newcommand{\ESP}{\mathcal E_{\mathrm{SP}}}
\newcommand{\clp}{\operatorname{clip}}

\newcommand{\norm}[1]{\lVert #1\rVert_\infty}

\newcommand{\doi}[2]{\href{https://doi.org/#1}{#2}}
\newcommand{\AKRS}{\textsc{akrs}}
\begin{document}
\thispagestyle{empty}
\begin{center}
 {\fontsize{23}{26}\selectfont\bfseries Subgame perfect equilibria\\[2pt] in finite quitting games\par}
 \vspace{6pt}{\large\PaperAuthors\par}
 \vspace{2pt}{\normalsize Universidad Cat\'olica del Uruguay\par}
 \vspace{5pt}{\small\PaperDate\par}
\end{center}
\begin{abstract}
\noindent
Every undiscounted quitting game with at most four players admits a periodic subgame-perfect \(\eps\)-equilibrium in independent strategies for every \(\eps>0\). Four is the largest number of players for which existence is guaranteed. We construct a five-player game that admits a pure Nash equilibrium but no subgame-perfect \(\eps\)-equilibrium for sufficiently small \(\eps>0\), even allowing nonperiodic strategies. For any finite number of players, existence holds when each player weakly prefers quitting alone to perpetual continuation. This answers the question of Ashkenazi-Golan, Krasikov, Rainer and Solan (2026). For five or more players, we show that the payoffs from quitting alone and from perpetual continuation guarantee existence, regardless of the remaining payoffs, if and only if all players weakly prefer the same alternative. We also determine exactly how large the failure of approximate subgame perfection can be for any given values of these two payoff vectors.
\end{abstract}

\section{Introduction}\label{sec:intro}

In a quitting game the first players to stop determine everyone's payoff. A plan that works at the outset can leave a player with a strong incentive to deviate later. If a player first deviates at date \(t\), the gain at the outset equals the gain at \(t\) times the probability of reaching \(t\). Can independent stopping rules leave little to gain from changing plans after \emph{every} history?

\citet[Section~2.1 and Definition~2.2]{akrs26}, hereafter \AKRS, ask whether the set of limiting subgame-perfect equilibrium payoffs is nonempty. They assume that each player strictly prefers quitting alone to waiting forever. Under this assumption they record existence as known for two and three players and open for four or more.\footnote{See \AKRS, footnote~5. For the earlier results they cite \citet{vt89}, \citet{ls98} and \citet{solan99}.}

Under their assumption the answer is yes for every finite number of players, even allowing indifference. With at most four players we can dispense with the comparison entirely. The players can use periodic strategies from the first date, with a period that may depend on the accuracy.

With five players the answer can change. In our example just one player prefers perpetual play to quitting alone. A threat of a joint exit tomorrow induces this player to quit today. This gives a pure Nash equilibrium, but one of the players making the threat would gain by waiting if called upon to quit. We show that every independent profile leaves a positive gain somewhere, bounded away from zero uniformly over profiles.

Changing one payoff from a simultaneous exit restores existence. What, then, can we infer from the payoffs to quitting alone and to perpetual play? With five or more players, failure is possible exactly when two players have strict preferences in opposite directions. In that case consider the largest payoff advantage of perpetual play over quitting alone and the largest advantage in the other direction. The smaller advantage is the sharp upper bound on the infimum of worst-subgame regret across games with those two payoff vectors.

\citet[Theorem~1]{otte} and \citet[Theorem~1]{moustakas} prove that every finite quitting game admits approximate Nash equilibria. Appendix~\ref{app:ordinary} gives a short proof and derives uniform equilibrium payoffs. Otte obtains periodic play and asks about incentives after every history \citep[p.~34]{otte}. In a larger class of exit games, \citet[Theorem~8.1 and Corollary~8.5]{recurrence} proves the existence results under the weak perpetual-payoff restriction and under the rival condition in Theorem~\ref{thm:main}\textup{(iii)} below. His Example~8.6 rules out one profile working for two perpetual payoff vectors. He then asks whether periodic approximation is always possible when the vector is fixed first \citep[p.~35]{recurrence}. Our five-player game answers this question negatively even with a single quit action and certain termination upon quitting.

We build directly on \citet[Sections~2--3]{otte}. He tracks groups of one-stage equilibria by Brouwer degree and observes that a deviator who waits reaches a date whenever the \emph{opponents} wait until then. We adapt his degree argument to favor waiting by an amount proportional to a player's own quit probability. A rival's incentive to avoid that player's solo exit then bounds the cumulative gain from waiting.

If a solo exit hurts no rival, a stationary fixed point reduces the problem to a smaller set of players. Starting with four leaves at most three, who can use stationary play or a cycle. Sections~\ref{sec:five} and~\ref{sec:further} explain what changes with a fifth player. Section~\ref{sec:perpetual} derives the sharp regret bound.

\paragraph{Related work.}
\citet[Theorem~1.2]{sv01} obtain cyclic subgame-perfect \(\eps\)-equilibria under restrictions on a player's payoff from quitting, including in ties. \citet{simon12} studies the topology of the one-stage equilibrium correspondence. \citet{ss20} derive stationary sufficient conditions and prove general existence with public randomization. \citet{akrs24} describe limiting play by absorption paths, which allow both continuous absorption and discrete jumps. \AKRS\ study the payoffs supported by a class of such paths in which one player randomizes at a time. Our existence argument allows simultaneous quitting and uses only private randomization.

\section{The game and the results}\label{sec:model}

Let \(I=\{1,\ldots,n\}\) be a finite set of players. At each date \(t=1,2,\ldots\), the players simultaneously choose whether to quit or continue. If the set \(S\) of quitters is nonempty, play ends with payoff \(r(S)\in\RR^n\). Otherwise the game proceeds to the next date. Perpetual continuation pays \(c\in\RR^n\). Payoffs are undiscounted. Write \(s_i=r_i(\{i\})\).

A profile \(p=(p_t)_{t\ge1}\) specifies quit probabilities \(p_t=(p_{i,t})_{i\in I}\) at every date at which play is still possible. Players randomize independently. Let \(p^{[t]}\) denote the profile starting at date \(t\), and let \(\gamma(p)\) be the expected payoff vector. The profile is a \emph{subgame-perfect \(\eps\)-equilibrium} if
\begin{equation}\label{eq:spe}
 \gamma_i(\sigma_i,p_{-i}^{[t]})\le \gamma_i(p^{[t]})+\eps
 \quad\text{for every }t,\ i,\ \text{and strategy }\sigma_i .
\end{equation}
This includes histories of unanimous continuation with probability zero. From each starting date a player can draw in advance the first date at which their private randomization would prescribe quitting along the history of continued play \citep[Section~6]{rsv01}. Thus it suffices to check every deterministic stopping date, including infinity. A profile has period \(T\ge1\) if \(p_{t+T}=p_t\) for all \(t\).

\clearpage
\begin{theorem}\label{thm:main}
Each of the following conditions suffices for a periodic subgame-perfect \(\eps\)-equilibrium in independent strategies at every \(\eps>0\).
\begin{enumerate}
 \item[\rm (i)] There are at most four players.
 \item[\rm (ii)] For every player \(i\), \(c_i\le s_i\).
 \item[\rm (iii)] For every \(j\), there is a rival \(i\ne j\) with \(r_i(\{j\})\le s_i\).
\end{enumerate}
Under \textup{(iii)}, the same profile at each accuracy works for all \(c\in\RR^n\). Under \textup{(i)}, this simultaneous conclusion holds as soon as \(r_i(\{j\})\le s_i\) for even one pair \(i\ne j\).
\end{theorem}

As in \AKRS, a \emph{subgame-perfect equilibrium payoff} is a vector \(w\) for which there are profiles \(p^\eps\) satisfying \eqref{eq:spe} for each \(\eps>0\) with \(\lim_{\eps\downarrow0}\gamma(p^\eps)=w\). Write \(\ESP\) for the set of these vectors.

\begin{corollary}\label{cor:akrs}
Under any condition of Theorem~\ref{thm:main}, \(\ESP\ne\varnothing\). In particular, this holds for every finite \(I\) under the assumption \(c_i<s_i\) of \AKRS.
\end{corollary}
\begin{proof}
For the fixed game take profiles with errors \(1/k\). Their payoffs lie in the compact convex hull of \(c\) and the finitely many \(r(S)\). Choose a subsequence with indices \(k_\ell\) whose payoffs converge to \(w\). For each \(\eps>0\) use the first term of this subsequence with \(1/k_\ell\le\eps\). The chosen indices tend to infinity as \(\eps\downarrow0\), giving the required family.
\end{proof}

The limit concerns payoffs. In the three-player example of \citet{solan01}, exact equilibrium can fail \citep[Section~4.1]{akrs24}.

\paragraph{What do the two payoff vectors guarantee?}
For a game \(G\), let
\[
 D_G(p)=\sup_{t,i,\sigma_i}
 \bigl[\gamma_i(\sigma_i,p_{-i}^{[t]})-\gamma_i(p^{[t]})\bigr],
 \qquad D_*(G)=\inf_p D_G(p).
\]
The infimum is over all independent profiles, including nonperiodic ones.
Thus \(D_*(G)=0\) precisely when a subgame-perfect \(\eps\)-equilibrium
exists for every \(\eps>0\). By the compactness argument above, this
is also equivalent to \(\ESP\ne\varnothing\).

Fix \(s,c\in\RR^n\). Let \(\mathcal G(s,c)\) contain all games with
these own solo and perpetual payoffs. All other entries are finite
and can vary without a common bound. Write
\[
 u=\max_i\pos{c_i-s_i},\qquad v=\max_i\pos{s_i-c_i}.
\]
Here \(\pos{x}=\max\{x,0\}\). Each number measures the largest payoff advantage in one direction.

\begin{theorem}\label{thm:threshold}
For every \(s,c\),
\[
 \max_{G\in\mathcal G(s,c)}D_*(G)=
 \begin{cases}
 0,&n\le4,\\[2pt]
 \min\{u,v\},&n\ge5.
 \end{cases}
\]
\end{theorem}

Four is therefore the largest player count guaranteeing subgame-perfect
approximation. For \(n\ge5\), all games in \(\mathcal G(s,c)\) admit it
exactly when \(c\le s\) or \(c\ge s\) coordinatewise.
Section~\ref{sec:perpetual} gives the proof.

\clearpage
\paragraph{Normalization and notation.}
Subtract \(s_i\) from every payoff to \(i\), including \(c_i\), and divide by a common positive number so that all payoffs upon quitting lie in \([-1,1]\). Keep the symbols \(r,c,\eps\) in these units. The scale depends only on the nonempty coalitions. Write \(A_j=r(\{j\})\) and \(A_{ij}=(A_j)_i\), so \(A_{ii}=0\). Say that \(j\) \emph{hurts} \(i\) if \(A_{ij}<0\). Put
\[
 H=\{j\in I: A_{ij}\ge0\ \text{for all }i\}.
\]
The condition that some \(A_{ij}\le0\) for \(i\ne j\) also appears in \citet[Theorem~1]{otte} and \citet[Theorem~1]{moustakas}. They obtain approximate Nash equilibria with a common finite deadline under this condition. Our simultaneous conclusion concerns deviations from every starting date.

A single player chooses the better of quitting and waiting forever. Henceforth \(n\ge2\). Section~\ref{sec:negative} treats \(H=\varnothing\). Section~\ref{sec:positive} treats \(H\ne\varnothing\) and covers additional games with five or more players.

\section{When every solo exit hurts a rival}\label{sec:negative}

We first construct a period satisfying a local comparison at every date. We then control deviations across arbitrarily many repetitions. For earlier results relating the two steps see \citet[Propositions~2.3--2.4]{sv01} and \citet[Theorems~3.4--3.5]{akrs24}.

\subsection{A local comparison and a periodic profile}\label{sec:local}

Write \(p\) for a single date's vector of quit probabilities and \(x\) for the payoff vector if everyone continues. Let \(S\) be the random set of quitters and \(S_{-i}=S\setminus\{i\}\). Put
\[
 q(p)=1-\prod_{i\in I}(1-p_i),\qquad
 O_i(p)=\prod_{k\ne i}(1-p_k),\qquad m_i(p)=1-O_i(p).
\]
The payoffs from quitting and continuing at that date are
\begin{align*}
 Q_i(p)&=\E_p\, r_i(S_{-i}\cup\{i\}),\\
 W_i(x,p)&=O_i(p)x_i+
    \sum_{\varnothing\ne T\subseteq I\setminus\{i\}}\Pr_p(S_{-i}=T)\,r_i(T).
\end{align*}
The prescribed payoff is
\begin{equation}\label{eq:map}
 G_p(x)=(1-q(p))x+\sum_{\varnothing\ne T\subseteq I}\Pr_p(S=T)\,r(T).
\end{equation}
Its \(i\)th coordinate equals \(p_i Q_i+(1-p_i)W_i\).

Fix \(0<\theta\le1\). We say that \(p\) passes the comparison at \(x\) with error \(\alpha\) if, for every \(i\),
\begin{equation}\label{eq:test}
\begin{aligned}
 p_i>0 &\ \Longrightarrow\quad W_i(x,p)\le Q_i(p)-\theta p_i+\alpha,\\
 p_i<1 &\ \Longrightarrow\quad Q_i(p)-\theta p_i\le W_i(x,p)+\alpha .
\end{aligned}
\end{equation}
We hold the proposed \(p_i\) fixed in the term \(\theta p_i\) when comparing the two actions. The adjustment appears only in \eqref{eq:test}. We always compute payoffs by \eqref{eq:map}.

The adjustment affects the two deviations differently. If a player waits for one date and resumes the prescription, the gain is at most \(\alpha p_i\). If instead the player quits, the adjustment can cost at most \(\theta p_i(1-p_i)\). A stopping rule incurs the latter cost at most once.

\begin{lemma}[Finite lists]\label{lem:lists}
For every \(0<\eta\le1\) and \(M>0\), there are a finite list \(p_1,\ldots,p_T\) and a terminal value \(x_{T+1}\in[-1,1]^n\) such that
\[
 \sum_{t=1}^{T} q(p_t)\ge M,\qquad x_t=G_{p_t}(x_{t+1}),
\]
and each \(p_t\) passes \eqref{eq:test} at \(x_{t+1}\) with error \(\eta\).
\end{lemma}

A bound on the sums would give a continuous function decreasing at every zero-error step with positive absorption. Appendix~\ref{app:lists} rules this out by grouping one-stage solutions by components of sublevel sets, following \citet[Section~3]{otte}. The argument still applies because the adjustment is continuous and vanishes when everyone waits.

For repetition we adapt the contraction argument of \citet[proof of Proposition~2.3]{sv01}. We obtain a contraction over a block even when individual dates have little or no absorption.

\begin{lemma}[Repetition]\label{lem:repeat}
For any \(0<\alpha\le1\) there is a periodic profile with positive probability of absorption in one period that passes \eqref{eq:test} with error \(\alpha\) at its actual continuation values at every date. The profile and these values are independent of \(c\).
\end{lemma}
\begin{proof}
Set \(\eta=\alpha/3\). On a list from Lemma~\ref{lem:lists}, mark the first date. After each mark, mark the next cut as soon as the sum of \(q(p_t)\) since the last mark reaches one. A cut just after the last date is allowed. Each completed sum is less than two. Taking \(M\) large and covering the cube by finitely many sets of sup diameter at most \(\eta\) gives marked cuts \(a<b\) with \(\norm{x_a-x_b}\le\eta\).

The block \(a,\ldots,b-1\) has survival
\[
 P=\prod_{t=a}^{b-1}(1-q(p_t))\le \exp\Big(-\sum_{t=a}^{b-1} q(p_t)\Big)\le e^{-1}.
\]
The map from its terminal value to its initial value is affine with linear part \(P\) times the identity. At \(x_b\) its displacement is at most \(\eta\). Replacing \(x_b\) by its fixed point therefore moves that value by at most \(\eta/(1-P)\). Every suffix map is nonexpansive, so this bounds the change at each cut. The fixed point and its intermediate values are the actual payoffs on repetition, since survival over \(k\) complete periods is \(P^k\) from every phase. This includes \(P=0\).

Keep the probabilities fixed. Only \(W_i\) depends on the continuation, with Lipschitz constant at most one. The new error is at most \(\eta+\eta/(1-P)\le\alpha\).
\end{proof}

\subsection{The probability of reaching a date under a deviation}\label{sec:bound}

Assume \(H=\varnothing\). Fix a player \(j\) and choose a rival \(i\) with \(A_{ij}=-a<0\). For a periodic profile from Lemma~\ref{lem:repeat}, start at any phase and number the ensuing dates \(t=1,2,\ldots\). Let \(x_t=(x_{i,t})_{i\in I}\) be the vector of continuation payoffs from \(t\). Write
\[
 h_t=p_{j,t},\quad O_t=O_j(p_t),\quad m_t=1-O_t,\quad
 u_t=\prod_{s<t}O_s,\quad d_t=\norm{x_t-A_j}.
\]
Thus \(u_t\) is the probability of reaching \(t\) if \(j\) waits until then. In particular, \(u_1=1\).

\begin{lemma}\label{lem:reach}
Let \(b=\theta a/(1+\theta)\). If \(\alpha<b\), then
\begin{equation}\label{eq:reach}
 \sum_{t\ge1}u_t h_t\le\frac{5}{b-\alpha}
 \qquad\text{and}\qquad u_t\longrightarrow0 .
\end{equation}
\end{lemma}
\begin{proof}
Suppress the date index and write \(d'=d_{t+1}\). If all opponents wait, \(j\)'s quit gives \(A_j\) and continuation gives \(x_{t+1}\). On the complementary event any coordinate differs from \(A_j\) by at most two. Consequently
\begin{equation}\label{eq:dist}
 d\le (1-h)O d'+2m .
\end{equation}
If \(h>0\), the first comparison in \eqref{eq:test}, \(Q_j\le m\) and \(W_j\ge -O d'-m\) give
\begin{equation}\label{eq:owner}
 \theta h\le \alpha+O d'+2m .
\end{equation}
This also holds for \(h=0\).

Now use the rival \(i\). Quitting immediately gives \(i\) at least \(-h-m\), since only a simultaneous quit can give a negative payoff and the probability that someone else quits is at most \(h+m\). The gain from quitting immediately is at most \(\alpha+\theta p_i\le\alpha+m\) by \eqref{eq:test}, including when \(p_i=1\) and the gain is zero. The prescribed payoff to \(i\) is at most \(-a+d\). Hence
\[
 a\le h+\alpha+d+2m\le h+\alpha+O d'+4m .
\]
Multiply by \(\theta\), substitute \eqref{eq:owner} and divide by \(1+\theta\). Since \((2+4\theta)/(1+\theta)\le3\), we get \(b\le\alpha+O d'+3m\). Multiplying by \(h\) and using \eqref{eq:dist} yields
\begin{equation}\label{eq:tel}
 (b-\alpha)h\le O d'-d+5m .
\end{equation}
Multiplication by \(u_t\) makes the distance terms telescope. Through any date \(T\) we have
\[
 (b-\alpha)\sum_{t=1}^T u_t h_t
 \le u_{T+1}d_{T+1}-d_1+5(1-u_{T+1})\le 5,
\]
where \(d_{T+1}\le2\). If \(u_t\) had a positive limit, then \(\sum_t h_t\) would be finite. Periodicity would force every \(h_t\) to vanish, contradicting almost sure absorption of the profile.
\end{proof}

\begin{proposition}\label{prop:harm}
If each column of \(A\) has a nonpositive off-diagonal entry, then for each \(\eps>0\) one periodic profile satisfies \eqref{eq:spe} for every \(c\).
\end{proposition}
\begin{proof}
First suppose every column has a strictly negative entry. For player \(j\) the gain from a pure stop at date \(T\), relative to the prescription from the starting phase, is exactly
\[
 \sum_{t<T}u_t\big(W_{j,t}-x_{j,t}\big)
       +u_T\big(Q_{j,T}-x_{j,T}\big),
\]
where \(W_{j,t}=W_j(x_{t+1},p_t)\) and \(Q_{j,t}=Q_j(p_t)\). Indeed, the event of reaching the next date when waiting has conditional probability \(O_t\), so the continuation values cancel in the sum. By \eqref{eq:test},
\[
 W_{j,t}-x_{j,t}=h_t(W_{j,t}-Q_{j,t})\le\alpha h_t,\qquad
 Q_{j,t}-x_{j,t}\le (1-h_t)(\alpha+\theta h_t)\le\alpha+\theta/4 .
\]
By Lemma~\ref{lem:reach}, opponents eventually quit even if \(j\) never does. Thus the never-quit deviation is covered by taking \(T\to\infty\), and the gain from any deviation is at most
\begin{equation}\label{eq:finalreg}
 \theta/4+\alpha\left(1+\frac{5}{b-\alpha}\right).
\end{equation}
First choose \(\theta>0\) so that \(\theta/4<\eps\). With one rival fixed for each player, choose \(\alpha>0\) small enough that \eqref{eq:finalreg} is at most \(\eps\) for all players. Lemma~\ref{lem:repeat} supplies the same profile for all of them and the estimates start at any phase.

For the weak inequalities, lower the off-diagonal zeros in the singleton columns to \(-\xi\) with \(0<\xi<\min\{1,\eps/4\}\). Use the strict case with accuracy \(\eps/2\). For these fixed strategies in the original game, every prescribed or deviating payoff changes by at most \(\xi\) in every subgame. Thus regret rises by at most \(2\xi\), uniformly in \(c\).
\end{proof}

\section{When some solo exit hurts no rival}\label{sec:positive}

Suppose \(H\ne\varnothing\). If \(c\ge0\) coordinatewise, perpetual continuation is an exact equilibrium in every subgame. If some \(j\in H\) has \(c_j\le0\), let \(j\) quit with probability \(h>0\) each date while the others continue. Player \(j\) earns zero and cannot improve. A rival \(i\) earns \(A_{ij}\ge0\). A planned stop gives \(A_{ij}\) if \(j\) exits earlier and has expected payoff \(h\,r_i(\{i,j\})\le h\) conditional on reaching the stop. The gain is at most \(h\) from every date. This proves part~\textup{(ii)} of the theorem together with Proposition~\ref{prop:harm}.

We next allow arbitrary \(c\). If all off-diagonal entries of \(A\) are positive, \(H=I\) and the preceding cases exhaust all \(c\). Suppose from now on that some off-diagonal entry is nonpositive. We seek one profile for each accuracy, valid simultaneously for all \(c\).

\subsection{Two rates and a reduction of the player set}

If \(j\in H\) and \(A_{jk}\le0\) for some \(k\ne j\), give \(j\) rate \(h\) and \(k\) rate \(h^2\), with everyone else continuing. This is the two-rate construction of \citet[arXiv version, Lemma~2.2]{ss20}. To see why it works, couple it to the preceding profile with only \(j\) quitting. The probability that \(k\) plans to quit no later than \(j\) is
\[
 \frac{h^2}{h+h^2-h^3}\le h.
\]
Thus every prescribed payoff changes by at most \(2h\). The same estimate applies to any deviation by a rival of \(j\), since \(j\)'s plan is unchanged. In particular, a deviation by \(k\) faces exactly the old opponents. Each rival can therefore gain at most \(5h\). Player \(j\) can earn at most \(h^2\) by any stop, since an earlier exit by \(k\) pays at most zero and only a tie can yield a positive payoff. This gives \(j\) a gain of at most \(2h+h^2\). Both players use positive rates, so everyone faces eventual absorption by opponents, for every \(c\).

The remaining case has
\begin{equation}\label{eq:strictrow}
 A_{jk}>0\qquad (j\in H,\ k\ne j).
\end{equation}
Thus \(I\setminus H\ne\varnothing\). Remove \(H\) in any order, then repeatedly remove any player whom no remaining player hurts. Let \(D\) be the ordered list of those removed, and \(J\) the remaining set. This reduction follows the normal-player construction of \citet{simon12} and \citet[arXiv version, Section~2.3]{ss20}, with removal also allowed at indifference. Removed players still choose actions in the stationary game below.

For each \(k\notin H\), choose someone whom \(k\) hurts. By \eqref{eq:strictrow} this person lies outside \(H\), and cannot be removed while \(k\) remains. In particular, a last remaining player outside \(H\) could never be removed. Hence \(|J|\ge2\), and within \(J\) every player both hurts someone and is hurt by someone. Each player in \(D\) receives a nonnegative payoff whenever a member of \(J\) quits alone.

\subsection{A stationary alternative}\label{sec:stationary}

Write \(A_J=(A_{ij})_{i,j\in J}\). The following argument uses lower bounds on stationary quitting probabilities. It gives a complementarity condition of the kind studied by \citet{ss20} while retaining all the players in the fixed point.

\begin{lemma}\label{lem:stationary}
Either stationary profiles give subgame-perfect approximate equilibria at every accuracy simultaneously for all \(c\), or for each vector \(e\in(0,\infty)^J\) there exists \(v\) such that
\begin{equation}\label{eq:comp}
 v\ge e,\qquad A_Jv\ge0,\qquad (v_i-e_i)(A_Jv)_i=0\quad(i\in J).
\end{equation}
\end{lemma}
\begin{proof}
Against stationary opponents with \(m_i>0\), let \(R_i\) be the conditional expected payoff from continuing given that someone else quits on this date. Never quitting yields \(R_i\). Stopping at date \(t\) yields \(R_i+(1-m_i)^{t-1}(Q_i-R_i)\). The best response therefore pays \(\max\{Q_i,R_i\}\). The prescribed payoff, by conditioning on absorption, equals
\begin{equation}\label{eq:ratio}
 \frac{p_i Q_i+(1-p_i)m_i R_i}{q},
 \qquad q=p_i+(1-p_i)m_i .
\end{equation}

Fix \(e>0\) coordinatewise. For small \(\tau>0\) impose lower bounds \(l_i=\tau e_i\) for \(i\in J\) and \(l_i=\tau^2\) for \(i\in D\). On \(\prod_i[l_i,1]\) every \(m_i\) is positive. By Brouwer's fixed point theorem there is a fixed point of the continuous map with coordinates
\begin{equation}\label{eq:stationary}
 p\longmapsto
 \clp_{[l_i,1]}\big(p_i+Q_i-R_i-\sqrt{\tau}\,\mathbf 1_{\{i\in D\}}\big),
\end{equation}
where clipping denotes projection onto the interval. The small subtraction ensures that removed players use their lower bounds when they are nearly indifferent and all rates are small.

At an interior coordinate, \(|Q_i-R_i|\le\sqrt{\tau}\). At \(p_i=1\), quitting is optimal. At \(p_i=l_i\), any advantage of quitting is at most \(\sqrt{\tau}\), and any disadvantage is weighted by \(l_i/q\) in \eqref{eq:ratio}. Hence regret is at most \(\sqrt{\tau}+2\max_i l_i/q\) in every subgame.

Take such fixed points along a sequence \(\tau\downarrow0\). If \(q/\tau\) is unbounded, a subsequence proves the first alternative. Otherwise every \(p_i\le q\) is \(O(\tau)\), so \(Q_i=O(\tau)\). We show in removal order that \(p_i=\tau^2\) for all \(i\in D\) for small enough \(\tau\). Earlier removed players quit with probability \(O(\tau^2)\) by induction. Multiple opposing quits also have probability \(O(\tau^2)\), by independence. All other singletons pay \(i\) at least zero. Since \(m_i\ge\tau\min_{k\in J}e_k\), we get \(R_i\ge-O(\tau)\). Thus \(Q_i-R_i<\sqrt{\tau}\), forcing the lower bound in \eqref{eq:stationary}.

Pass to a subsequence with \(p_J/\tau\to v\ge e\). For \(i\in J\) the first-order terms are
\[
 m_iR_i=\tau(A_Jv)_i+o(\tau),\qquad m_iQ_i=O(\tau^2).
\]
Now \(p_i<1\), so \(R_i\ge Q_i\), with equality eventually if \(v_i>e_i\). This proves~\eqref{eq:comp}.
\end{proof}

\subsection{At most three remaining players}\label{sec:cycle}

Suppose the stationary construction has not already given the conclusion. By Lemma~\ref{lem:stationary} take \(v>0\) with \(A_Jv\ge0\). If \(|J|=2\), both off-diagonal entries are negative, which is impossible. If \(|J|=3\), every row has a negative entry and must therefore have a strictly positive entry as well. Since every column has a negative entry, the three negative entries occupy different rows and columns.

Relabel \(J=\{1,2,3\}\) in cyclic order. A solo exit by \(i\) pays \(-a_i<0\) to \(i+1\) and \(b_i>0\) to \(i-1\), with indices taken modulo three. The inequalities \(b_{i+1}v_{i+1}\ge a_{i-1}v_{i-1}\) give
\[
 K=\frac{b_1b_2b_3}{a_1a_2a_3}\ge1 .
\]
If \(K=1\), all three inequalities bind. Give these players rates \(\lambda v_i\) and let everyone else continue. For \(i\in J\), \(m_iR_i=O(\lambda^2)\) because \(A_Jv=0\), and \(m_i\) is of order \(\lambda\). Thus \(R_i,Q_i=O(\lambda)\). For \(i\in D\), \(R_i\ge-O(\lambda)\) since only multiple exits can hurt a waiting player, and \(Q_i=O(\lambda)\). Thus regret tends to zero as \(\lambda\downarrow0\).

Suppose \(K>1\). We construct three successive blocks with one player randomizing in each. Cyclic play with three players goes back to \citet{ftv97}. For the subdivision of a solo move see \citet[Section~4.1]{akrs24} and the planar construction of \citet{cowgill}.

Write a payoff vector as \(y/z\) with \(z>0\). Prepending a date at which only \(i\) quits, with probability \(u/(z+u)\), changes the numerator and denominator to \(y+uA_i\) and \(z+u\). Starting with \(y_J=(0,1,0)\), use in backward order
\[
 u_1=1/a_1,\qquad u_2=b_1u_1/a_2,\qquad u_3=b_2u_2/a_3 .
\]
The three numerator updates are
\begin{equation}\label{eq:triangle}
 (0,1,0)\ \xrightarrow{1}\ (0,0,b_1u_1)\
 \xrightarrow{2}\ (b_2u_2,0,0)\ \xrightarrow{3}\ (0,K,0).
\end{equation}
Choose the initial denominator and remaining coordinates as
\[
 z=\frac{u_1+u_2+u_3}{K-1},\qquad
 y_d=\frac{\sum_{i=1}^3 u_i A_{di}}{K-1}\quad(d\in D).
\]
All coordinates and the denominator now multiply by \(K\). Thus \(y/z\) returns to its initial value. Play the moves in reverse order, periodically. Each survival probability is the ratio of the old denominator to the new one. Their product is \(1/K<1\), so the periodic payoff recursion has a unique solution. The constructed values are therefore the actual payoffs from every phase.

Divide each \(u_i\) into finitely many positive parts, updating \(z\) after each part, so that every quit probability is at most \(\eps\). This leaves the endpoints unchanged. Throughout a block all numerator coordinates are nonnegative, and the coordinate of the player who randomizes stays zero. For the three active players this follows from \eqref{eq:triangle} by linear interpolation. For the others it follows from \(A_{di}\ge0\).

Continuing and then resuming the prescription gives exactly the prescribed value to every player at every date. Quitting immediately gives at most \(\eps\), since only a tie can yield more than zero. The prescribed value is nonnegative. Thus any finite stop gains at most \(\eps\), regardless of the number of dates spent waiting. Opponents eventually quit almost surely from every phase, which also covers never quitting.

\subsection{Conclusion of the proof and scope}\label{sec:end}

\begin{proof}[Proof of Theorem~\ref{thm:main}]
Proposition~\ref{prop:harm} proves \textup{(iii)}. Together with the first paragraph of Section~\ref{sec:positive}, it proves \textup{(ii)}. For \textup{(i)}, if \(H=\varnothing\) we have \textup{(iii)}. Otherwise the stationary reductions either finish the proof or remove at least one player. With \(n\le4\), this leaves at most three, covered by Section~\ref{sec:cycle}. Whenever some off-diagonal entry is nonpositive, only constructions independent of \(c\) are needed.
\end{proof}

The proof identifies two requirements for a possible failure with more players. First, some \(j\) must satisfy
\[
 c_j>0,\qquad A_{ij}>0\ \text{and}\ A_{ji}>0\quad\text{for every }i\ne j .
\]
Indeed, failure of \textup{(iii)} gives a column with every off-diagonal entry positive, and the stationary constructions force the other inequalities. Second, \(J\) must contain at least four players. Within \(J\) every player hurts someone and is hurt by someone, and \eqref{eq:comp} must be feasible for every strictly positive \(e\). Since \(j\) lies outside \(J\), the two requirements together need at least five players. The proof covers larger games whenever either requirement fails.

\subsection{Why the four-player bound is sharp}\label{sec:five}

If the reduction leaves four of five players in \(J\), why not apply
Theorem~\ref{thm:main}\textup{(i)} to those four? In the three-player
cycle only one rival can quit at a time and the probabilities can be
made small. This gives the removed player little incentive to join.
An equilibrium of the four remaining players can lose that property.

Take the game in Section~\ref{app:payoffs} with \(d=1/200,\lambda=1\)
in its original units. Players \(0,1,2,3,4\) get zero from quitting
alone and \((1,-1,-1,-1,-1)\) from perpetual play. Remove 0. Having 3
quit surely every date and everyone else wait is exactly subgame
perfect. Players 1 and 4 get 2 and 4 by waiting and zero by joining.
Player 2 gets \(-1\) either way. Player 3 gets zero by quitting and
\(-1\) by waiting forever.

Now restore player~0, who earns 1 by waiting and \(1.01\) by joining 3.
Could 3 quit less often? Allow 3's probability to vary by date while
everyone else waits. From every date players 0 and 2 earn 1 and
\(-1\), respectively, even if 3 never quits. If 3 quits today with
probability \(q\), the gains from quitting today are
\[
      \underbrace{1.01q-1}_{\text{player 0}}
      \qquad\text{and}\qquad
      \underbrace{1-q}_{\text{player 2}} .
\]
Reducing \(q\) discourages 0 from joining but gives 2 a chance to
escape a loss by quitting first. The larger gain is minimized at
\(q=200/201\), where both gains equal \(1/201\).

What if 0 quits alone? The four rivals receive
\((2,1.005,20,2)\), respectively. Each would get only 1 by joining 0
unilaterally. Yet if the rivals always wait, 0 earns zero by quitting
at any finite date and 1 by waiting forever.

A pure Nash equilibrium from date one illustrates the distinction.
Player 0 quits today. If everyone waits, 3 and 4 quit together
tomorrow. Facing that joint exit, 0 earns \(1-10^6\) by waiting and
\(1.01-10^6\) by joining. The threat deters 0 from waiting today.
In the threatened subgame, however, 4 can earn 4 by waiting instead
of zero by quitting.

The bound \(1/201\) applies only when 3 is the sole possible quitter.
Checking finite deviations alone also misses a problem. Against
rivals who always wait, 0 can postpone a sure quit for any finite
number of dates without improving, yet gains 1 by waiting forever.

\paragraph{The unrestricted bound.}
Proposition~\ref{prop:obstruction} in Appendix~\ref{app:five} gives
\(D_*(G)\ge10^{-14}\) for this fixed game and its extension to every
\(n>5\). Thus \(\ESP=\varnothing\). The example falls outside the
assumption of \AKRS\ because 0 prefers perpetual play to quitting alone.

A sufficiently accurate profile would force each player's opponents
to quit eventually from every date. Tracking both prescribed and
best deviation payoffs would then let us repeat a segment with
arbitrarily little extra regret. Its length is unrestricted.

On this period at least one rival must have a small continuation
payoff at every date. Otherwise the rivals' incentives to wait make
waiting forever too attractive for 0. We bound how often 3 participates
in the first exit. A coalition payoff inequality then keeps 2's payoff
positive. Players 2, 4 and 1 must in turn quit so rarely that 0 quits
alone with probability above \(0.927\) from every date. This pays
all four original rivals more than \(1/2\), a contradiction.

\clearpage
\subsection{Further sufficient conditions for any number of players}\label{sec:further}

The example raises a question about simultaneous exits. When do
the payoffs from waiting and joining preserve existence? We give
two sufficient conditions. Under either, for every \(\eps>0\)
one periodic profile in independent strategies satisfies
\eqref{eq:spe} for \emph{all} perpetual vectors \(c\).

Return to the normalization of Section~\ref{sec:model}. Suppose
\(\varnothing\ne H\ne I\) and \(A_{jk}>0\) whenever \(j\in H\)
and \(k\ne j\), as in \eqref{eq:strictrow}. The players in \(H\)
benefit from every opposing solo exit.

\paragraph{A fixed mixture of waiting and joining.}
Suppose each \(j\in H\) can choose a number \(\alpha_j\in[0,1]\)
such that for every nonempty \(T\subseteq I\setminus\{j\}\),
\[
  \alpha_j r_j(T)+(1-\alpha_j)r_j(T\cup\{j\})\ge0.
\]
Conditional on some rival quitting, waiting with probability
\(\alpha_j\) guarantees \(j\) at least the solo payoff, whichever
rivals quit. The same mixture must work against every \(T\). In
particular, waiting alone may suffice for one player and joining
every exit for another. The mixture is a test on the payoffs.
The equilibrium probabilities may vary over time.

This is a corollary of Proposition~S1 in the supplement.
Take \(v_j=1\) and \(\beta_j=\alpha_j\) for \(j\in H\) and set
every other coefficient to zero. The general test also uses the
incentives of the players who take part in an exit.

\paragraph{When joining can reduce a loss.}
Suppose \(H=\{0\}\) and 0 weakly prefers joining every nonempty
opposing coalition \(T\) to waiting, so \(r_0(T\cup\{0\})\ge r_0(T)\).
For each \(i\ne0\), suppose either
\[
  r_i(\{0,i\})\le0
  \quad\text{or}\quad
  \begin{cases}
    r_i(\{0,i\})\le r_i(\{0\}),\\
    r_i(S)\ge0 \text{ for every } S\ni i .
  \end{cases}
\]
Each \(i\ne0\) hurts a player other than 0, since \(i\notin H\) and
\(A_{0i}>0\). If \(A_{i0}=0\) for some \(i\ne0\), every solo exit
leaves some rival weakly worse off than quitting alone, so
Theorem~\ref{thm:main}\textup{(iii)} applies. Otherwise \(A_{i0}>0\)
for all \(i\ne0\), and Proposition~S4 of the supplement applies.
Its proof considers an earlier exit by 0 and checks the rivals'
incentives to join it.

\paragraph{Changing a single payoff.}
In the example of Section~\ref{sec:five}, let only
\(\lambda=r_2(\{0,2\})\) vary, in the example's original units.
Both waiting and joining give 0 a loss when 3 and 4 quit together,
so no fixed mixture passes the first test.
The second test applies when \(\lambda\le0\). Joining any opposing
exit adds \(0.01\) to player 0's payoff. Player 2 meets the first
alternative, and players 1, 3 and 4 meet the second.

For \(0<\lambda<1.005\), Appendix~\ref{app:five} rules out
subgame-perfect approximation at the specified \(c\).
For \(\lambda\ge1.005\), having 0 and 2 quit surely at every date is
an exact subgame-perfect equilibrium. Player 2 then earns at least
as much by joining 0 as by waiting. The singleton payoffs and the
conflict over 3's quit probability are identical in all three cases.

\clearpage
\section{The role of perpetual payoffs}\label{sec:perpetual}

Return to the original payoff units. Changing one tie payoff in Section~\ref{sec:further} restores existence
with \(s\) and \(c\) unchanged. What can these two vectors guarantee
across \emph{all} games with the same \(s\) and \(c\)?

\begin{proof}[Proof of Theorem~\ref{thm:threshold}]
Theorem~\ref{thm:main}\textup{(i)} covers \(n\le4\). Suppose \(n\ge5\).

\paragraph{Two ways to limit regret.}
If everyone always waits, a unilateral deviation gives a mixture
of \(c_i\) and \(s_i\). Thus \(D_*(G)\le v\).

Replace \(c_i\) by \(\min\{c_i,s_i\}\) for each player.
Theorem~\ref{thm:main}\textup{(ii)} gives a periodic profile with
regret at most \(\eps\). Restoring \(c\) weakly increases every
prescribed payoff and raises each deviation payoff by at most \(u\)
in every subgame. Thus \(D_*(G)\le u+\eps\) for every \(\eps>0\).
This proves the upper bound and settles \(uv=0\).

\paragraph{A game attaining the bound.}
Suppose \(u,v>0\). Subtract \(s_i\) from each of player \(i\)'s
receipts, so that the required perpetual vector is \(z=c-s\).
Label a player attaining \(u\) as 0. Some rival has \(z_i=-v\).
Use the example of Section~\ref{sec:five} with the additional players
of Appendix~\ref{app:five} when needed. Multiply its nonempty exit payoffs by a common factor \(M>0\).
We claim that at the required perpetual vector \(z\) every independent
profile has worst-subgame regret at least
\[
                     \min\{u,v,10^{-14}M\}.
\]
Fix a profile. If perpetual play has positive probability from some date, the
probability of any quit on sufficiently late tails tends to zero.
Indeed the corresponding tail products of survival probabilities
tend to one. The rival with \(z_i=-v\) then receives a payoff tending
to \(-v\) and can get a payoff tending to zero by quitting immediately.
Hence worst-subgame regret is at least \(v\).

Next suppose play ends almost surely from every date, but some
player \(j\)'s opponents have positive probability of never quitting
from some date. On late tails their probability of ever quitting
tends to zero. Consequently \(j\) quits alone with probability tending
to one. If \(j=0\), the prescribed payoff tends to zero while waiting
forever yields a payoff tending to \(u\). For \(j=1,2,4\) or an additional player,
respectively, players 3, 4, 1 or 4 get \(-M\) against \(j\) alone
and zero by joining. Quitting immediately therefore gains \(M+o(1)\).
For \(j=3\), write \(q\) for 3's current quit probability. The immediate
gains of 2 and 0 are \(M(1-q)+o(1)\) and \(M(1.01q-1)+o(1)\).
Their maximum is at least \(M/201+o(1)\), uniformly in \(q\).

Finally suppose every player's opponents eventually quit almost
surely from every date. Neither the prescribed profile nor any
unilateral deviation can lead to perpetual play. Replacing \(z\)
by \(M(1,-1,\ldots,-1)\) therefore leaves every gain unchanged.
This replacement gives exactly the scaled game of
Proposition~\ref{prop:obstruction}, so regret is at least \(10^{-14}M\).

This proves the claim. Take \(M=10^{14}\min\{u,v\}\) and add
\(s_i\) back to each player's receipts. The resulting game in
\(\mathcal G(s,c)\) attains the upper bound.
\end{proof}

For \(u,v>0\), every \(M>0\) gives failure. If each \(s_i\) lies
in the interior of a given payoff interval and each \(c_i\) lies in
it, choosing \(M\) small keeps all payoffs in that interval.
Propositions~S2 and~S3 in the supplement instead fix the exit
payoffs and vary \(c\).

\clearpage

\appendix
\section{A common descent argument}\label{app:lists}

We prove the finite-list lemma using a version of \citeauthor{otte}'s component argument \citep[Section~3, Lemmas S and A]{otte}. We compare two adjacent levels of a function. The same argument will also give a short proof of ordinary equilibrium existence in Appendix~\ref{app:ordinary}. The two applications use different functions and different action comparisons.

\subsection{The descent lemma and its application}\label{app:descent}

Fix \(0\le\theta\le1\). At \(x\), call a solution of \eqref{eq:test} with zero error a \emph{root}. For \(\theta=0\) these are the one-stage Nash equilibria. A root is active if \(q(p)>0\) and idle otherwise. Let \(B\subset\RR^n\) be a compact box. Write \(e_j\) for the \(j\)th unit vector.

\begin{lemma}[Descent]\label{lem:descent}
Let \(0<a\le1\), \(\lambda>0\), and suppose \(E=\{x\in B:\min_i x_i\le a\}\) is nonempty. No continuous function \(L:B\to\RR\) satisfies
\begin{equation}\label{eq:drop}
 G_p(x)\in B,\qquad L(G_p(x))\le L(x)-\lambda q(p)
\end{equation}
both for every root at every \(x\in B\) and for every solo move \(p=t e_j\), \(0\le t\le a/4\), at each \(x\in B\) with \(0\le x_j=\min_i x_i\le a\).
\end{lemma}

The strict positivity of the threshold \(a\) matters. We can approach \(E\) while all players still strictly prefer waiting against opponents who wait. In that region, every active root must have a substantial chance of absorption. This lets us move down one level without having to choose roots continuously.

\begin{proof}[Proof of Lemma~\ref{lem:lists} using Lemma~\ref{lem:descent}]
Fix \(\theta,\eta\) as in Lemma~\ref{lem:lists} and put \(B=[-1,1]^n\). Suppose all sums in that lemma are bounded by \(M\). Let \(V(y)\) be their supremum for terminal value \(y\), allowing the empty list. Each date contributes its conditional absorption probability even after an earlier sure exit. If \(p\) passes \eqref{eq:test} at \(y\) with error \(\eta\), appending \(p\) to lists with terminal \(G_p(y)\) gives
\[
 V(y)\ge q(p)+V(G_p(y)).
\]
The supremum need not be attained. To obtain a continuous function use
\[
 L(x)=\inf_{y\in B}\{V(y)+T\norm{x-y}\},\qquad T=4(M+1)/\eta .
\]
This function is \(T\)-Lipschitz. If \(p\) passes at \(x\) with error \(\eta/2\), take a minimizing sequence for \(L(x)\). Eventually \(V(y)+T\norm{x-y}\le L(x)+1\), so \(\norm{x-y}\le\eta/4\). Only the wait score changes, by at most \(\eta/4\). Thus \(p\) passes at \(y\) with error \(\eta\). As \(G_p\) maps the cube into itself with Lipschitz constant \(1-q(p)\),
\begin{align*}
 L(G_p(x)) &\le V(G_p(y))+T(1-q(p))\norm{x-y}\\
            &\le V(y)+T\norm{x-y}-q(p).
\end{align*}
Taking the limit proves \eqref{eq:drop} with \(\lambda=1\) for all such \(p\), in particular for every root.

Take \(a=\eta/4\). On the solo moves of Lemma~\ref{lem:descent}, the difference between \(j\)'s scores is \(x_j+\theta t\le a+a/4<\eta/2\). Each rival's advantage from quitting is at most \(2t\le\eta/2\) since \(x\ge0\). Thus these moves also satisfy \eqref{eq:drop}. Lemma~\ref{lem:descent} gives the contradiction.
\end{proof}

\clearpage
\subsection{Proof of the descent lemma}\label{app:degree}

\paragraph{Grouping roots.}
Let \(\Pi\) project coordinatewise onto \([0,1]^n\). For \(z\in\Omega=(-1,2)^n\), put \(p=\Pi z\) and
\[
 f_x(z)=z-\Pi\big(p+Q(p)-\theta p-W(x,p)\big).
\]
At a zero, \(z=p\). The projection fixes a lower endpoint when the adjusted quit score is weakly lower, an upper endpoint when it is weakly higher and an interior point only at equality. Thus the zeros are precisely the roots. We use Brouwer degree at zero modulo two \citep[Chapter~IV]{outerelo}. The total degree on \(\Omega\) is one. Deform the subtracted map linearly to a constant in the cube. All zeros stay in the cube, away from the boundary of \(\Omega\). The idle root exists exactly for \(x\ge0\). For \(x\) strictly positive, \(f_x(z)=z\) near zero, uniformly for nearby \(x\), so the idle root then has degree one.

Suppose \(L\) satisfies \eqref{eq:drop}. For a component \(V\) of \(\{L<b\}\) and \(x\in V\), group the roots at \(x\) according to whether their outputs \(G_p(x)\) belong to \(V\). All outputs lie below \(b\). Each component is relatively open and path connected by local path connectedness of the box. Its relative boundary lies at level \(b\).

The degree of the group with outputs in \(V\) is constant on \(V\). Indeed, the two groups are compact since \(V\) is open and closed in \(\{L<b\}\). Isolate them in disjoint open neighborhoods with disjoint closures in \(\Omega\). For nearby parameters each root stays in the neighborhood of its group, by compactness and continuity. Otherwise a convergent subsequence would yield a misplaced root at \(x\). Homotopy invariance along short parameter segments and excision now give local constancy. Write \(\iota(V)\) for this degree. The same reasoning applies along a path to active roots alone for any fixed target component, provided their outputs stay below its level and idle is uniformly isolated. Individual roots need not be isolated.

\paragraph{Two adjacent levels.}
Set \(d=\lambda a/8\). Choose the least integer \(\ell\) for which a component \(V\) of \(\{L<\ell d\}\) meets \(E\) and has \(\iota(V)=1\). This exists since \(L\) is bounded and the entire box qualifies above \(\max L\). A minimum \(v\) of \(L\) on \(V\) exists by compactness of its closure and the boundary level. No active root at \(v\) has output in \(V\) by strict decrease. Since degree one implies existence, the idle root must occur. Hence \(v\ge0\). In fact \(\min_i v_i>a\), since otherwise a solo segment stays in \(V\) and lowers \(L\).

Follow a path in \(V\) from \(v\) toward \(E\) up to the first point \(x\) with \(\min_i x_i=a\). Choose a minimizing \(j\) and follow \((1-t)x+t A_j\) to \(t=a/4\). The segment stays in \(V\) by \eqref{eq:drop}. Its endpoint \(w\) lies in \(E\), since \(A_{jj}=0\), and \(L(w)<(\ell-1)d\). On the entire path each coordinate is at least \(a/2\), since on the segment it is at least \((1-t)a-t\).

At any active root on this path, take \(i\) with \(p_i>0\). The probability of any opposing quit is at most \(q\). Since the solo payoff is zero, we have
\[
 a/2-2q\le (1-q)a/2-q\le W_i\le Q_i-\theta p_i\le q .
\]
Thus \(q\ge a/6\). Idle is uniformly isolated, and \eqref{eq:drop} lowers \(L\) by at least \(\lambda a/6>d\). All active outputs lie in \(\{L<(\ell-1)d\}\). Let \(C\) be its component containing \(w\). It lies in \(V\). The degree of active roots with outputs in \(C\) is zero at \(v\), hence also at \(w\). Restoring idle at \(w\) gives \(\iota(C)=1\). Since \(w\in E\), this contradicts minimality of \(\ell\) and proves Lemma~\ref{lem:descent}.\hfill\(\square\)

\clearpage
\section{Ordinary and uniform equilibrium}\label{app:ordinary}

Lemma~\ref{lem:descent} also gives a short proof of the theorem of \citet[Theorem~1]{otte} and \citet[Theorem~1]{moustakas}. It answers Solan's Problem~251* in \citet{rassias} and allows arbitrary \(c\).

\begin{proposition}[Otte, Moustakas]\label{prop:ordinary}
Every finite-player quitting game admits an independent \(\eps\)-Nash equilibrium from the initial date for every \(\eps>0\).
\end{proposition}

\subsection{The payoff after a finite block}\label{app:tail}

Center the payoffs as before, now scaling all of them, including \(c\), into \([-1,1]\). If \(c\ge0\) everyone can wait forever. Otherwise fix \(k\) with \(c_k<0\). Write \(\mu_i=\inf_{\sigma_{-i}}\sup_{\tau_i}\gamma_i(\tau_i,\sigma_{-i})\) for independent opponents. Having them wait forever gives \(\mu_k\le0\). Suppose the infimum \(g\) over independent profiles of the largest deviation gain at date one is positive.

Following \citet[equation~(2.4) and Lemma~3]{moustakas}, take a finite block \(P\) with terminal payoff \(z\) if all pass. Let \(H_P(z)\) be the prescribed payoffs, \(B_P(z)\) the best unilateral payoffs including passing, and \(R_P(z)=\max_i\{B_{P,i}(z)-H_{P,i}(z)\}\) the regret.

Write \(s_P\) for joint survival and \(o_i\) for survival by \(i\)'s opponents. The affine map \(H_P\) has linear part \(s_P\) times the identity. Player \(i\) can stop inside \(P\) or pass. Thus \(B_{P,i}\) is the maximum of constants and an affine function of \(z_i\) of slope \(o_i\). Hence \(B_P\) is monotone and nonexpansive. Appending a block \(T\) gives
\[
 H_{PT}=H_P\circ H_T,\qquad B_{PT}=B_P\circ B_T,\qquad s_{PT}=s_Ps_T .
\]

For \(z\in[-1,2]^n\) with \(z\ge\mu\), we claim
\begin{equation}\label{eq:tail}
 g\le R_P(z)+6\sqrt{s_P}.
\end{equation}
Let \(b_i\) be \(i\)'s probability of passing. Choose \(j\) maximizing \(o_j\). For \(i\ne j\), independence gives
\[
 o_i^2\le o_i o_j=s_P\prod_{\ell\notin\{i,j\}}b_\ell\le s_P .
\]
After \(P\), append a profile of opponents holding \(j\)'s best payoff below \(\mu_j+\xi\), and any strategy for \(j\). Prescribed payoffs change by at most \(3s_P\). The best payoff rises by at most \(\xi\) for \(j\), since \(z_j\ge\mu_j\), and by at most \(3o_i\le3\sqrt{s_P}\) for every other player. Let \(\xi\downarrow0\) to get \eqref{eq:tail}. This argument controls gains from date one. The players asked to deter \(j\) in the tail may themselves want to deviate once play reaches it.

We will also use \(B_P(\mu)\ge\mu\). For each \(i\) separately append opponents holding \(i\) below \(\mu_i+\xi\). The best payoff against the combined opponents lies between \(\mu_i\) and \(B_{P,i}(\mu)+\xi\). Again let \(\xi\downarrow0\).

\paragraph{A single shift.}
We adapt \citet[Lemma~4]{moustakas} and the deviation allowance of \citet[Section~2]{otte}. Choose \(0<h<1/4\) so small that \(3h+6\sqrt{2h}<g\) and every positive \(\mu_i\) exceeds \(2h\). On \(B=\prod_i[\mu_i-h,1]\) define
\[
 L(x)=\sup_P\{2h(1-s_P)-R_P(x+h\mathbf1)\}.
\]
Including the empty block gives \(0\le L\le2h\). The functions in the supremum are uniformly \(2\)-Lipschitz, so \(L\) is continuous. Every block scoring above \(-h\) has regret below \(3h\), hence \(s_P>2h\) by \eqref{eq:tail}.

\clearpage
\subsection{Applying the descent lemma}\label{app:shift}

Put \(a=h^2\). At a single date \(p\), write \(q=q(p)\) and \(y=G_p(x)\). We claim
\begin{equation}\label{eq:shift}
 y\in B,\quad B_p(x+h\mathbf1)\le y+(h+aq)\mathbf1
 \quad\Longrightarrow\quad L(y)\le L(x)-a q .
\end{equation}
Take a nearly maximizing \(P\) at \(y\) with score above \(-h\) and append \(p\). The prescribed continuation after \(P\) changes from \(y+h\mathbf1\) to \(y+(1-q)h\mathbf1\). Thus prescribed payoffs fall by \(s_P qh\), while best payoffs rise by at most \(aq\) by the premise and monotonicity and nonexpansiveness of \(B_P\). The absorption reward rises by \(2hs_Pq\). The net increase is at least \((h s_P-a)q\ge aq\). Let the approximation error vanish to obtain \eqref{eq:shift}.

At any one-stage Nash equilibrium, \(y=B_p(x)\), so
\[
 \mu\le B_p(\mu)\le B_p(x+h\mathbf1)\le y+h\mathbf1 .
\]
Also \(y\le\mathbf1\) by averaging. Hence \(y\in B\) and \eqref{eq:shift} applies. For a solo move \(p=t e_j\) with \(0\le x_j=\min_i x_i\le a\) and \(t\le a/4\), a rival \(i\) gets \(y_i\ge-t\). Quitting pays at most \(t\le y_i+h\), and waiting at the shifted terminal pays \(y_i+(1-t)h\). Thus \(\mu_i\le B_{p,i}(x+h\mathbf1)\le y_i+h\). Player \(j\)'s best score is \(x_j+h=y_j+h+tx_j\le y_j+h+ta\). Since \(\mu_j\le x_j+h<2h\), we have \(\mu_j\le0\le y_j\). This gives both premises of \eqref{eq:shift}. As \(\mu_k\le0\), the set \(E\) is nonempty. Lemma~\ref{lem:descent} with \(\theta=0,\lambda=a\) gives the contradiction, proving Proposition~\ref{prop:ordinary}.\hfill\(\square\)

\subsection{Uniformity over long evaluations}\label{app:uniform}

Pay \(c\) each date before the first exit and \(r(S)\) from the exit onward. Let \(\gamma^\omega\) denote expected payoffs for nonnegative date weights summing to one. We use \citeauthor{sv01}'s uniformity argument \citep[Proposition~2.13]{sv01}, in the truncation form of \citet[p.~2]{moustakas}, with the weights of \citet[Corollary~3]{otte}.

\begin{corollary}\label{cor:unif}
Every finite-player quitting game has a uniform equilibrium payoff. There exists \(v\) such that for every \(\eps>0\) one independent profile is an \(\eps\)-equilibrium with payoff within \(\eps\) of \(v\) for every evaluation with sufficiently small \(\sup_t\omega_t\).
\end{corollary}
\begin{proof}

Fix a profile \(\sigma\) of initial regret \(z\), with independent private dates \(T_i\). Put \(a_t=\sum_i\Pr(t<T_i<\infty)\) and let \(M\) be the largest within-player payoff range. The date-\(t\) payoff equals the terminal payoff when dates later than \(t\) are replaced by infinity. This changes the expected prescribed payoff by at most \(M a_t\). Under a deviation, the truncated deviating date is itself admissible, so only truncating opponents can cost another \(M a_t\). Hence for every deviation
\[
 \gamma_i^\omega(\tau_i,\sigma_{-i})-\gamma_i^\omega(\sigma)
 \le z+2M\sum_t\omega_t a_t,\qquad
 \norm{\gamma^\omega(\sigma)-\gamma(\sigma)}\le M\sum_t\omega_t a_t .
\]
As \(a_t\to0\), the sum vanishes with \(\sup_t\omega_t\) by splitting off a finite prefix. By compactness take a subsequential payoff limit \(v\) in Proposition~\ref{prop:ordinary} as regret tends to zero. Choose one profile with \(z<\eps/2\) and payoff within \(\eps/2\) of \(v\). Both bounds follow, in particular for long averages and patient discounts.
\end{proof}

For a periodic profile from Theorem~\ref{thm:main} with error \(\eps/2\), apply the estimate at each of its finitely many phases. One bound on \(\sup_t\omega_t\) then gives regret at most \(\eps\) after every history when weights start afresh. Payoffs can vary by phase.

\clearpage
\section{A five-player obstruction to subgame perfection}\label{app:five}

We prove the lower bound used in Sections~\ref{sec:five} and~\ref{sec:perpetual}.
Keeping two parameters free costs little in the proof and explains
the change of outcome in Section~\ref{sec:further}. Throughout this
appendix we use the displayed units, write \(D(p)=D_G(p)\), and
reset the local notation for probabilities and bounds.

\subsection{The game and the lower bound}\label{sec:table}

Center the own solo payoffs at zero. Start with five players. Use the labels \(0,1,2,3,4\), with \(N=\{1,2,3,4\}\). Fix
\[
 k=10^6,\quad 0\le d\le1/200,\quad \lambda\in\RR,\quad
 \delta=1/100,\quad \alpha=1/4,\quad c=(1,-1,-1,-1,-1).
\]
Write \(T=S\cap N\). Among members of \(N\), the singleton receipts,
with recipients in rows, and their payoffs when waiting against 0 are
\[
 A=
 \begin{pmatrix}
 0&4&2&-1\\
 \alpha&0&-1&\alpha\\
 -1&-1&0&4\\
 2&-1&4&0
 \end{pmatrix},
 \qquad b=(2,1+d,20,2).
\]
These rules specify all 31 nonempty coalitions, listed in
Section~\ref{app:payoffs}.
\begin{itemize}
\item Player 0 receives zero on \(\{0\}\). For \(T\ne\varnothing\) the
receipt is \(1-k\,\one_{\{3,4\}\subseteq T}+\delta\,\one_{0\in S}\).
\item A sole exit of 0 pays \(b\) to \(N\). When 0 quits with others,
the waiting members of \(N\) receive \(2,1,20,2\), respectively.
Each quitting member receives 1, with the sole exception
\(r_2(\{0,2\})=\lambda\). Thus \(d\) changes only \(r_2(\{0\})\).
\item When \(0\notin S\), each waiting \(i\in N\) receives
\(\sum_{j\in T}A_{ij}\). Player 2 receives this same sum even when
quitting. Players 1 and 4 get zero if they quit. Player 3 gets 8 if
quitting together with 4 and zero if quitting without 4.
\end{itemize}

\paragraph{More players.}
If there are \(l=n-5\ge1\) additional players, each receives \(-1\)
at perpetual play, zero when quitting and \(2l\) when waiting at
absorption. For the original five, use the same table after replacing
all additional quitters by player 2. Count 2 only once, whether or
not 2 also quits. Thus a sole exit by any additional player hurts 4.
We call the set used for these five receipts the effective coalition.

\begin{proposition}\label{prop:obstruction}
For every \(n\ge5\), if \(0<\lambda<1+d\), put
\(\eta=\min\{1,\lambda\}\) and \(\tau=1+d-\lambda\). Then
\[
 D_*(G)\ \ge\ L :=
 \min\left\{10^{-14}\eta,\frac{\tau}{1.01+2\cdot10^6\tau}\right\}>0 .
\]
In particular \(D_*(G)\ge10^{-14}\) for \(d=1/200,\ \lambda=1\).
The strict inequality \(D_*(G)>0\) persists on an open set of payoffs.
\end{proposition}

The proof occupies Sections~\ref{sec:periods}--\ref{sec:conclude}.
Proposition~S5 of the supplement gives the upper bounds and the
converse outside this interval.

\subsection{The five-player payoff table}\label{app:payoffs}

The left block gives the payoffs without 0 and the right block adds
0 to the same set. The first entry on the left is perpetual play.
Entries in each block are in player order. Write
\[
 D=1+d,\qquad B=1+\delta,\qquad C=1-k,\qquad F=1-k+\delta .
\]
\begin{center}
\small
\setlength{\tabcolsep}{6pt}
\begin{tabular}{@{}l rrrrr @{\qquad} rrrrr@{}}
\toprule
&\multicolumn{5}{c}{\(S=T\)}&\multicolumn{5}{c}{\(S=T\cup\{0\}\)}\\
\cmidrule(lr){2-6}\cmidrule(l){7-11}
\(T\)&0&1&2&3&4&0&1&2&3&4\\
\midrule
% PAYOFFS-START
\(\varnothing\)&1&$-1$&$-1$&$-1$&$-1$&0&2&$D$&20&2\\
\(\{1\}\)&1&0&0.25&$-1$&2&$B$&1&1&20&2\\
\(\{2\}\)&1&4&0&$-1$&$-1$&$B$&2&$\lambda$&20&2\\
\(\{3\}\)&1&2&$-1$&0&4&$B$&2&1&1&2\\
\(\{4\}\)&1&$-1$&0.25&4&0&$B$&2&1&20&1\\
\addlinespace
\(\{1,2\}\)&1&0&0.25&$-2$&1&$B$&1&1&20&2\\
\(\{1,3\}\)&1&0&$-0.75$&0&6&$B$&1&1&1&2\\
\(\{1,4\}\)&1&0&0.5&3&0&$B$&1&1&20&1\\
\(\{2,3\}\)&1&6&$-1$&0&3&$B$&2&1&1&2\\
\(\{2,4\}\)&1&3&0.25&3&0&$B$&2&1&20&1\\
\(\{3,4\}\)&$C$&1&$-0.75$&8&0&$F$&2&1&1&1\\
\addlinespace
\(\{1,2,3\}\)&1&0&$-0.75$&0&5&$B$&1&1&1&2\\
\(\{1,2,4\}\)&1&0&0.5&2&0&$B$&1&1&20&1\\
\(\{1,3,4\}\)&$C$&0&$-0.5$&8&0&$F$&1&1&1&1\\
\(\{2,3,4\}\)&$C$&5&$-0.75$&8&0&$F$&2&1&1&1\\
\(\{1,2,3,4\}\)&$C$&0&$-0.5$&8&0&$F$&1&1&1&1\\
% PAYOFFS-END
\bottomrule
\end{tabular}
\end{center}

At \(d=1/200,\ \lambda=1\) the bound \(10^{-14}\) uses the units displayed
above. Dividing all receipts by \(10^6\) puts this five-player
table in \([-1,1]\) with \(D_*\ge10^{-20}\). The strict sign of
the bound is invariant under positive rescaling.

\paragraph{Why these incentives matter.}
Player 0 likes every opposing solo exit but suffers a large loss
when 3 and 4 quit together. Joining a nonempty opposing set always adds
\(\delta\). This limits how large an opposing quit probability can be.
Conversely, everyone in \(N\) prefers to let 0 quit alone.
When 0 quits alone, all four receive strictly positive payoffs.
Leaving them all comfortably above zero in a continuation would make 0
want to wait through the proposed play.

The proof exploits the tension between players 3 and 4.
A low payoff to 3 limits the probability of a quit by 4 because 3 can
join it for 8. We show that a low payoff to 3 must also imply a low
\emph{payoff} to 4. Otherwise, as dates are prepended, almost all the
quitting must come from 3. Player 2 cannot sustain the resulting losses.
We then bound how often the two low payoffs can occur with 3 active.

\subsection{From arbitrary strategies to periods}\label{sec:periods}

We must track best replies as well as prescribed payoffs.
See \citet[Example~2]{sv01} for the risk of repeating a
segment and \citet[Section~2]{otte} for the role of opposing survival.
The following reduction concerns the full independent strategy space.

\begin{lemma}\label{lem:period}
If \(D_*<\rho=L\), there is a periodic profile
with \(D(p)<\rho\) and at least two distinct players who
quit with positive probability somewhere in the period.
\end{lemma}
\begin{proof}
Take a profile with \(D(p)<\rho\). If some tail has positive
probability of perpetual play, the probability of any exit in later
tails tends to zero by the positive infinite survival product.
Members of \(N\) could then gain nearly one by quitting immediately.

Thus every tail absorbs almost surely. If the opponents of \(j\) have
positive perpetual survival from some date, their probability of ever
quitting on late tails tends to zero. The payoffs tend to the solo
column of \(j\). A sole 0 would gain one by waiting forever. Against
a sole 1, 2 or 4, respectively, players 3, 4 or 1 would gain at least
one in the limit by quitting immediately. The same holds for 4 against
a sole additional player. Against a sole 3, write \(p_3\) for the
current quit probability. Immediate quits by 2 and by 0 respectively
give gains \(1-p_3+o(1)\) and \((1+\delta)p_3-1+o(1)\).
The larger is at least \(\delta/(2+\delta)+o(1)=1/201+o(1)\).

It follows that each player's opponents absorb almost surely from every
date. Mark successive cuts, or boundaries between dates, far enough
apart that each player's opposing survival between marks is at most
\(1/2\). Record prescribed payoffs and suprema of deviation payoffs at
the marks. Two distinct marks have both vectors within any given
\(\xi>0\) in sup norm, by boundedness on this fixed game.

Repeat the intervening dates. The map taking a terminal prescribed
payoff to its value at the start of the block has slope equal to joint
survival. Each best-response map is the maximum of fixed stopping
scores and the pass score, an affine function of slope equal to
opposing survival. Both maps contract by at least a factor of two.
Thus the fixed points on repetition differ from the old terminal labels
by at most \(2\xi\). Each intervening suffix map is nonexpansive, so
the regret at any phase rises by at most \(4\xi\). Opposing absorption
ensures that these fixed points evaluate the actual periodic strategies
even for a deviator who never quits. Take \(4\xi<\rho-D(p)\).
\end{proof}

For a contradiction fix such a period and repeat it in both directions.
Use the error budget \(\eps=2\rho\le2\cdot10^{-14}\eta\).
We have \(\rho/\tau<100/101\). Write \(x\) for the
prescribed payoff if everyone continues on the date under consideration,
and \(y\) for the payoff including that date. In chronological order
the payoff at a cut is the \(y\) of the next date. When prepending a
date we move from \(x\) to \(y\).

\paragraph{Proof strategy.}
We will show that some member of \(N\) must have a small payoff
at every cut. Then we bound how often 3 can take part in first exit.
A linear inequality on the actual coalition payoffs will force player
2's continuation always to be positive. In turn 2, 4 and 1 must
almost always wait. This leaves 0 quitting alone so often that no
member of \(N\) can have a small payoff.

\subsection{One-date comparisons and cumulative errors}\label{sec:accounting}

At a date let \(a\) be the probability that at least one additional
player quits, zero if there are none. Let \(\tilde p_2\) be player
2's actual quit probability. Write
\(p_2=a+(1-a)\tilde p_2\) for the probability that 2 belongs to
the effective coalition. For the others use their actual probabilities
\(h=p_0,p_1,p_3,p_4\). These five effective events are independent.
For \(p=(p_1,\ldots,p_4)\) put
\[
 m=1-\prod_{i\in N}(1-p_i),\qquad
 O_i=\prod_{j\in N\setminus\{i\}}(1-p_j),\qquad J=(1-h)(1-m).
\]
Let \(Q_i\) be the return from quitting immediately and \(W_i\) that
from waiting one date and resuming, using the five effective choices.
For 2 the latter calculation sets the entire group to wait for one
date. Actual waiting by 2 gives \(aQ_2+(1-a)W_2\).
In all cases \(y_i=(1-p_i)W_i+p_iQ_i\) and \(Q_i\le y_i+\rho\).
The table gives
\begin{align}
 W_0&=(1-m)x_0+m-kp_3p_4,
 & Q_0-W_0&=\delta m-(1-m)x_0,                          \label{eq:zero}\\
 W_i&=(1-h)\big(O_i x_i+(Ap)_i\big)+hb_i,
 & Q_i&=h+8(1-h)p_4\,\one_{i=3} \quad(i=1,3,4).         \label{eq:other}
\end{align}
For player 2 we get
\begin{equation}\label{eq:two}
 Q_2=h\big(1+(\lambda-1)O_2\big)+(1-h)\big(\alpha(p_1+p_4)-p_3\big),
 \qquad W_2-Q_2=O_2\big((1-h)x_2+\tau h\big).
\end{equation}

For any interval of dates let \(\omega_t\) be the joint probability
of reaching date \(t\) from the chronological start of the interval.
For a finite interval its terminal cut has reach \(T=\prod_t J_t\).
For a whole infinite suffix \(T=0\). In either case
\(\sum_t\omega_t p_{it}\) is the probability that the first effective
coalition within the interval includes \(i\), and is at most one.

\begin{lemma}\label{lem:cost}
For every interval and \(i\in\{0,1,2,3,4\}\),
\begin{equation}\label{eq:cost}
 \sum_t\omega_t p_{it}\pos{W_{it}-Q_{it}}\le\eps .
\end{equation}
For \(i\ne2\) the bound is \(\rho\). If \(W_2-Q_2\ge b'O_2\)
throughout the interval for some \(b'>0\), then
\(\sum_t\omega_t p_{2t}O_{2t}\le\rho/b'+\rho/2\).
\end{lemma}
\begin{proof}
First use actual choices and actual waiting returns. Write \(v\)
for a player's current probability of quitting and \(W\) for that
player's actual waiting return. Let \(V,V'\) be the suprema of
deviation payoffs now and at the next cut. Using \(V'\) as the
continuation value after waiting gives \(V=\max\{Q,W(V')\}\).
This recursion holds for suprema even if no best response attains them.
Suppressing the player's index gives
\[
 V-y=(1-v)\big(V-W(V')\big)+v(V-Q)+J(V'-x).
\]
All terms are nonnegative. The middle term dominates
\(v\pos{W-Q}\). Iterating gives an upper bound of \(\rho\) on its
reach-weighted sum. This suffices for all players except 2.

Each additional player can obtain \(2l\) by waiting forever, since an
opponent recurs in the period. That player's participation in first
absorption thus has probability at most \(\rho/(2l)\) from any date.
Consequently \(\sum_t\omega_t a_t\le\rho/2\).
For player 2 the actual estimate just proved reads
\[
 \sum_t\omega_t(1-a_t)\tilde p_{2t}\pos{W_{2t}-Q_{2t}}\le\rho .
\]
The extra term for \(a_t\) costs at most \((1+d)\rho/2\), by
\eqref{eq:two} and \(x_2\le1+d\). This proves \eqref{eq:cost}.
For the last claim divide the displayed bound by \(b'\) before
adding the contribution of the additional players. The factor \(O_2\)
counts dates on which none of 1, 3 and 4 quits.
\end{proof}

Write \(e_i=y_i-W_i=p_i(Q_i-W_i)\). In particular \(W_i-y_i\le\eps\)
and \(\sum_t\omega_t\pos{-e_{it}}\le\eps\), also for the effective
choice of player 2.

\subsection{Controlling player 0}\label{sec:owner}

A sufficiently large quit probability of 0 gives players 1--4 a surplus.
We first show that, starting with such a surplus, the rivals would
keep it as we prepend dates. Their behavior would then make waiting
forever too attractive for 0. A second argument uses the incentives
of 4 to reduce the bound on 0's quit probability further.

\begin{lemma}\label{lem:cut}
Put \(H=\max h\) over the period, and \(\kappa=1/300\).
At every date \(h<3/4\), \(1-m\ge\kappa\), and at every cut
\begin{align}
 \min\{x_1,x_2/\eta,x_3,x_4\}&<\gamma=3\cdot10^{-5},                         \label{eq:small}\\
 x_0&\ge-1200\eps,\qquad x_1,x_3,x_4\ge-\eps,\qquad
 x_2\ge-\beta,\quad
 \beta=\frac{\tau H}{1-H}+360000\eps .                              \label{eq:lower}
\end{align}
On every interval, \(\sum_t\omega_t|e_{it}|\le301\eps\) for \(i\in N\).
\end{lemma}
\begin{proof}
Suppose \(x_1,x_3,x_4\ge\gamma/2\) and \(x_2\ge\gamma\eta/2\).
Only 2 needs a lower threshold as the tie payoff approaches zero.
First,
\(1-m\ge\kappa\) on such a date. Otherwise \(Q_0-W_0>1/200\)
by \(x_0\le1+\delta\), so \(1-h\le200\eps\).
Players 1, 3 and 4 then prefer waiting by at least \(1/2\) since
their receipts have absolute value at most 20. Also
\(W_2-Q_2\ge\tau hO_2\) by \eqref{eq:two}. As \(m=1-O_2+p_2O_2\),
Lemma~\ref{lem:cost} gives
\(m\le6\eps+\rho/[\tau(1-200\eps)]+\rho/2<1-\kappa\), a contradiction.

Now \(W_2-Q_2\ge (1-h)\kappa\gamma\eta/2\). Hence
\((1-h)p_2\le2\eps/(\kappa\gamma\eta)\le4\cdot10^{-7}\).
For 4 and 1 in turn, \eqref{eq:other} gives
\[
 W_4-Q_4\ge\gamma/2-2(1-h)p_2,\qquad
 W_1-Q_1\ge\gamma/2-2(1-h)p_4 .
\]
Indeed replacing \(x_i\) by \(\gamma/2\) and \(O_i\) by
\(1-\sum_{j\in N\setminus\{i\}}p_j\) gives these bounds.
Each premium is at least \(10^{-5}\), giving
\(p_4,p_1\le2\cdot10^{-9}\eta\).
For 3 use \((1-h)(1-O_3)<5\cdot10^{-7}\) and
\((1-h)(p_1+p_2+4p_4)<5\cdot10^{-7}\) to get the same premium.
Hence \(p_3\le2\cdot10^{-9}\eta\).

Suppose some cut violates \eqref{eq:small}. Prepend dates
while the inputs meet the half thresholds. On any such string
Lemma~\ref{lem:cost} and the premiums just proved give
\[
 \sum_t\omega_t(p_{1t}+p_{3t}+p_{4t})\le3\cdot10^5\eps,\qquad
 \sum_t\omega_t(1-h_t)p_{2t}\le2\cdot10^7\eps/\eta .
\]
Thus the probability of first exit without 0 is below
\(5\cdot10^{-7}\). Players 1, 3 and 4 receive at least 1 with 0
and at least \(-2\) otherwise. Their entrance payoffs are above
\(\gamma-1.5\cdot10^{-6}>\gamma/2\). Player 2 receives at least
\(\eta\) with 0 and can suffer a loss only if 3 participates,
with probability at most \(10^5\eps\). Thus 2's entrance payoff is at least
\[
        (1-5\cdot10^{-7})\gamma\eta-10^5\eps>\gamma\eta/2.
\]
By induction and periodicity the estimates hold everywhere.

If 0 waits forever, some rival eventually quits. Conditional on the date
of that exit the expected loss from a joint quit by 3 and 4 is
\(kp_3p_4/m\le kp_4\). We compare this deviation with 0's prescribed
payoff, at most \(1.01\) times the probability that any rival
participates in first exit.

If \(\eta<0.999\), then \(\tau>0.001\), so the premium for 2 is
at least \(\kappa\gamma\eta/2\) even without the factor \(1-h\).
The preceding sums therefore bound the probability of any rival
participating by \(5\cdot10^{-7}\). Waiting forever gives 0
at least \(1-2\cdot10^{-9}k=0.998\), a contradiction.

If \(\eta\ge0.999\), all four payoffs are at least
\(\eta-1.5\cdot10^{-6}\) by applying the bounds on a whole suffix.
The same comparisons now give \(W_i-Q_i\ge0.99\) for \(i=1,3,4\)
and \(W_2-Q_2\ge\tau O_2\), since \(\tau\le0.006\).
Thus \(p_4\le\rho/0.99\). By Lemma~\ref{lem:cost} and
\(m=1-O_2+p_2O_2\), the probability that a rival participates in
first exit is at most \(4\rho+\rho/\tau+\rho/2\).
The deviation constraint implies
\[
 1\le\big(1+1.01\cdot4.5+k/0.99\big)\rho+1.01\rho/\tau
    <\big(2k+1.01/\tau\big)\rho\le1 .
\]
This proves \eqref{eq:small}.

We have \(y_1,y_3,y_4\ge h-\eps\) and
\(y_2\ge\min(\eta h,2h-1)-\eps\). For the latter, condition in the
quit score on whether 3 quits. It follows that \(h<3/4\) everywhere.
Thus \(1-m\ge\kappa\) unconditionally, since otherwise
\(1-h\le200\eps\).
In particular \(Q_0-W_0\le4\eps\) and \(Q_i-W_i\le300\eps\)
for \(i\in N\). Apply these inequalities on the date immediately
preceding each cut to get \(x_0\ge-1200\eps\) and
\(x_2\ge-\tau H/(1-H)-1200\eps/\kappa\).
The remaining lower bounds follow from \(Q_i\ge0\) for \(i=1,3,4\).
Finally \(e_i\le300\eps p_i\) for \(i\in N\). Lemma~\ref{lem:cost}
bounds the negative part and hence gives the claimed absolute estimate.
\end{proof}

\begin{lemma}\label{lem:zero}
At every cut
\begin{equation}\label{eq:link}
 x_4\le12x_0+2x_2+H+2\beta+10^{-7},\qquad
 H<10^{-4},\qquad \beta<0.000102.
\end{equation}
\end{lemma}
\begin{proof}
From the cut look forward to the first date with \(p_4\ge1/(3k)\),
excluding that date. Its entrance gives 4 at most \(H+3k\rho\)
by \(p_4(W_4-Q_4)\le\rho\). If no such date exists use the whole
suffix. Write \(P\) for the probability of first exit involving a
member of \(N\) on the chosen interval and \(U\) for the probability
that 0 quits alone there. As always, use effective coalitions.

If 0 waits throughout and resumes at the end, opposing exits are
at least as likely as \(P\). Each pays at least \(2/3\) in conditional
expectation since \(kp_3p_4\le m/3\). Thus \(x_0\ge(2/3)P-1201\eps\).
Also
\[
 x_2\ge U-P-\beta,\qquad x_4\le6P+2U+H+3k\rho .
\]
Eliminate \(U\) and use \(8P\le12(x_0+1201\eps)\).
The error \(12(1201\eps)+3k\rho\) is less than \(10^{-7}\).

Take a date with \(h=H\) and suppose \(h\ge10^{-4}\).
Write \(v=h/(1-h)\). Since \(y_1,y_3,y_4\ge h-\eps>\gamma\),
\eqref{eq:small} gives \(y_2<\gamma\eta\).
Thus \(Q_2\le y_2+\eps\) implies
\[
 p_3\ge \eta v/2+\alpha(p_1+p_4).
\]
In particular \(m>0\), \(m\le p_2+5p_3\), and \(p_4\le4p_3\).
Substitute \eqref{eq:other} into \(W_3-Q_3\le\eps/p_3\) and divide by
\(1-h\). Using \(-O_3x_3\le\eps\) from \eqref{eq:lower} and
\(p_3(1-h)\ge\eta h/2\) gives
\[
 \begin{aligned}
 19v &\le p_1+p_2+4p_4-O_3x_3+\frac{\eps}{p_3(1-h)}\\
     &\le p_1+p_2+4p_4+\eps+\frac{2\eps}{\eta h}
       <p_1+p_2+4p_4+10^{-5}v .
 \end{aligned}
\]
Consequently \(m>3v\). Put \(u=v/m\), \(z_i=p_i/m\). We will use
\[
           18.999 u < z_1+z_2+4z_4,\qquad u<1/3 .
\]
The inequality \(h(W_0-Q_0)\le\eps\) and the identity
\(y_0=Jx_0+(1+h\delta)m-kp_3p_4\) give
\[
 kp_3p_4\le (1+\delta)m+\eps/h+1200\eps<1.02m .
\]
Thus \(z_3z_4<0.0102u\) since \(v\ge10^{-4}\). It follows that
\(z_4^2\le4z_3z_4<0.0408u\), giving \(z_4<0.117\).

Player 1's waiting premium is at least
\((1-h)(0.4m-p_4)-\eps>0.07m\) since \(4p_2+2p_3\ge0.4m\).
Thus \(p_1\le15\eps/m<10^{-5}v\), and \(z_1<0.0001\).
Substituting in the bound on \(u\) gives \(u<0.078\). Returning
to \(z_4^2<0.0408u\) and substituting once more yields
\[
                         z_4<0.057,\qquad u<0.065.
\]
In fact \(p_2\ge v\). This follows immediately if \(z_2\ge0.1\).
Otherwise \(z_3>0.84\) since \(\sum z_i\ge1\). Then
\(z_4<0.0102u/0.84<0.013u\), so the inequality for 3 gives
\(p_2>18v\).

By \eqref{eq:two}, \(W_2-Q_2\le\eps/p_2\) now yields
\[
 x_2\le-\tau v+4\eps/(\kappa h),\qquad
 x_2+\beta\le 4\eps/(\kappa h)+360000\eps<2.5\cdot10^{-7}.
\]
Here it matters that \(h=H\). Since \(Q_2\ge y_2-\eps/p_2\),
\[
 z_3\le (1+d)u+\alpha(z_1+z_4)
            +\frac{\beta+\eps/p_2}{(1-h)m}
     <2.08u+0.25(z_1+z_4)+10^{-6},
\]
using \(\beta<1.006v\), \(1/(1-h)=1+v<1.065\), and \(m>3v\).
If \(z_3\ge0.12\), then \(z_4<0.0102u/0.12<0.0056\). Thus
\(u<0.054\) and the last display gives \(z_3<0.12\), a contradiction.
It follows that \(z_2>0.822\).

Player 4's willingness to wait, \(Q_4-W_4\le300\eps\), gives
\[
 (1-m)x_4\ge(1-p_4)(p_2-4p_3-2p_1-v-1200\eps)>0.25m.
\]
But \(W_0-Q_0\le\eps/h\) and the first claim give
\[
 (1-m)x_4\le12\delta m+12\eps/h+5\cdot10^{-7}
                      +h+10^{-7}<0.19m .
\]
Use \(m>3v\ge3\cdot10^{-4}\) and \(h\le v<0.065m\).
The contradiction proves the bound on \(H\), and the bound on
\(\beta\) follows.
\end{proof}

\subsection{Two small continuation payoffs}\label{sec:two}

We will use two ways to sum comparisons. Over arbitrary intervals
we retain the joint reaches in Lemma~\ref{lem:cost}. For a short
interval, measured by \(\sum_t\ell_t\) where
\(\ell=h+p_1+p_2+p_3+p_4\), we can omit them. In fact
\begin{equation}\label{eq:local}
 \sum_t\ell_t\le7\quad\Longrightarrow\quad
 \sum_t p_{it}\pos{W_{it}-Q_{it}}\le60\eps,\qquad
 \sum_t|e_{it}|\le3000\eps\quad(i\in N).
\end{equation}
The first bound also holds for 0. Split greedily into intervals
of length at most \(1/2\), counting longer dates individually.
Adjacent pieces have combined length above \(1/2\), so there are
at most 29 pieces. Within a piece joint reaches are at least
\(1/2\). Use \eqref{eq:cost} and \(Q_i-W_i\le300\eps\) for \(i\in N\).

\begin{lemma}\label{lem:pair}
Write \(s=0.001\) and \(r=0.015\). At every cut
\[
                         x_3\le s\ \Longrightarrow\ x_4<r.
\]
\end{lemma}
\begin{proof}
Suppose \(x_3\le s,\ x_4\ge r\). Prepend dates up to the first
time their total length reaches 2. This happens in finite time by
periodicity, and total length is at most 7. We show inductively that
the payoffs remain in \(x_3\le2s,\ x_4\ge r/2\). Consider any
initial string in this backward order whose inputs satisfy the
two inequalities. We include its last move. All sums in this proof
are unweighted. Write \(P_i\) for the sum of player \(i\)'s
probabilities on the string, including \(P_0=\sum h\).

\paragraph{Player 4 almost always waits.}
From \(Q_3-W_3\le300\eps\) and \eqref{eq:other},
\[
             p_1+p_2+4p_4\le 2s+\frac{19h+300\eps}{1-h}
                          <0.004.
\]
We use two convenient lower bounds from \eqref{eq:other},
\begin{equation}\label{eq:min}
 W_4\ge\min(x_4,r)-(1+r)p_2,\qquad
 W_1\ge\min(x_1,1)+h-3p_4 .
\end{equation}
For example, in the first bound replace \(x_4\) by \(\min(x_4,r)\)
and use \(1-O_4\le p_1+p_2+p_3\). Thus \(W_4-Q_4>0.003\),
\(y_4>r/6\), and \(P_4\le 2\cdot10^4\eps\) by \eqref{eq:local}.

\paragraph{When can 0 move?}
On any of our dates with \(x_2\le r/8\), \eqref{eq:link} gives
\(x_0>0.00028\). From \(W_2=y_2-e_2\) we find
\[
 p_3\le r/8+\alpha(p_1+p_4)
          +\frac{(1+d)h+\beta+|e_2|}{1-h}<0.0031.
\]
Then \(m<0.0071\), so \(W_0-Q_0>2\cdot10^{-4}\).
Consequently
\begin{equation}\label{eq:hsmall}
                       \sum_{x_2\le r/8} h\le3\cdot10^5\eps .
\end{equation}
There is also a bound through any output with \(y_1\le a\le0.00011\).
By \eqref{eq:min}, the sum of \(h\) from the starting cut through
that output is at most \(a+\eps+3P_4+3000\eps\).
Indeed a first coordinate at least 1 could not subsequently fall to
\(a\), since the total possible loss below 1 is at most
\(3P_4+3000\eps\). Below 1 the inequality telescopes.

\paragraph{Player 3's payoff stays small.}
If \(p_3\ge r/100\), then
\(y_3\le h+8p_4+100\eps/r<s\). If \(p_3<r/100\) and \(x_2>r/8\),
then \(y_2>r/10\) by \eqref{eq:two} and the bounds on \(p_1,p_4\).
Thus on a date with \(y_3>s\), either \(x_2\le r/8\) or
\(y_1<\gamma\) by \eqref{eq:small}. The preceding two bounds give
\(\sum_{y_3>s}h<3.1\cdot10^{-5}\). Since
\[
 \pos{y_3}\le\pos{x_3}+4p_4+20h+|e_3|,
\]
start at the last cut with third payoff at most \(s\) before any
given output. That output has \(y_3<2s\).

\paragraph{Total activity.}
Through the last output with \(y_1\le0.00011\) the sum of \(h\)
is below \(0.000111\). In the remaining string, or the
whole string if there is no such output, \(y_1>0.00011\).
Hence \(\sum p_1\le6\cdot10^6\eps\) there by \eqref{eq:local},
since \(W_1-Q_1\ge y_1-Q_1>10^{-5}\).

From the first input in this remaining string with \(x_2\le r/16\),
the coordinate stays below \(r/8\). Indeed while it is at most \(r/8\),
\eqref{eq:hsmall} applies and \eqref{eq:two} increases its positive
part by at most \(\alpha(p_1+p_4)+2h+|e_2|\) per date.
On the intervening string before that first input,
\(W_2-Q_2\ge (1-H)(\kappa r/16)>3\cdot10^{-6}\),
so \(\sum p_2\le2\cdot10^7\eps\). If there is no such input,
this estimate covers the entire remaining string. Summing
\[
 y_3-x_3\ge (20-2s)h-(1+2s)(p_1+p_2)-2sp_4-|e_3|
\]
on the intervening string gives \(\sum h<0.000101\),
using \(1-O_3\le p_1+p_2+p_4\).
Together these bounds give \(P_0<0.000213\).

On the entire string,
\[
 y_3-x_3\le \eps\ell-(1-H)(p_1+p_2)+4p_4+20h+|e_3|.
\]
It follows that \(P_1+P_2<0.0053\).
By \eqref{eq:min} the fourth coordinate stays above
\(r-(1+r)P_2-3000\eps>r/2\). This completes the induction.
At total length at least 2, we must have \(P_3>1.9\). But summing
the second player's payoff differences, with \(x_2\le1+d\) initially
and \eqref{eq:lower} throughout, yields
\[
 (1-H)P_3\le1+d+\beta(1+7)+\alpha(P_1+P_4)+2P_0+3000\eps<1.1.
\]
This contradiction proves the lemma.
\end{proof}

\subsection{The probability of a first exit involving 3}\label{sec:blocks}

We now work in chronological order and keep the reach weights, with no
restriction on the length of a string. Write \(R_i=\sum_t\omega_t p_{it}\)
on the interval in use. At every cut
\begin{equation}\label{eq:sum}
                    x_1+\tfrac34 x_3+\tfrac43 x_4>1.91 .
\end{equation}
Indeed the corresponding weighted sum of rows 1, 3 and 4 of \(A\)
is \((23/12,23/12,22/3,2)\). In the three waiting scores replace
the continuation coefficients \((1-h)O_i\) by \(J\), losing in total
at most \(\tfrac43\eps\ell\) by \eqref{eq:lower}. The remaining
terms sum to at least \((23/12)(1-J)\), since \(m\le\sum_{i\in N}p_i\).
Iterate with joint reaches over the whole suffix. The total loss is
at most \(11\eps\), by \(\sum\omega_t\ell_t\le5\) and
\eqref{eq:cost} for the negative parts of \(e_i\).

We will repeatedly sum the exact payoff equations with the joint
survival coefficient. For \(i\in N\) they read
\begin{equation}\label{eq:joint}
 y_i=Jx_i+L_i+(1-h)O_i p_i x_i+e_i ,
\end{equation}
where \(L_i\) denotes the terms of \(W_i\) independent of \(x_i\).
In particular the extra continuation term can be dropped in a
lower bound at a weighted cost of at most \(\beta\) by
\eqref{eq:lower}. For player 2 we also have
\begin{equation}\label{eq:charge2}
 \sum_t\omega_t p_{2t}\pos{x_{2t}}\le
 \frac{\eps}{(1-H)\kappa}<10^{-11},
\end{equation}
where \(x_{it}\) is the \emph{input} at date \(t\).
This follows from \eqref{eq:two} and \eqref{eq:cost}.

Mark a date when its output satisfies \(y_3\le s\). At a mark,
\(y_4<r\) and \(y_1>1.88\) by Lemma~\ref{lem:pair}
and \eqref{eq:sum}. Two estimates will be useful.

\begin{enumerate}
\item At a mark, \(p_3<0.3r\).
Indeed \(p_1\le2\eps\) by its waiting premium, and \(p_4<s\)
by \(Q_3\le y_3+\eps\). If \(p_2\ge s\), then
\(x_2\le10^{-11}/s\) by \eqref{eq:charge2} and
\eqref{eq:two} gives
\[
 p_3\le 10^{-11}/s+\alpha(p_1+p_4)
             +\frac{(1+d)H+\beta+301\eps}{1-H}<0.3r.
\]
If \(p_2<s\), then \(4(1-H)p_3\le r+s+302\eps\)
by the equation for 4.
\item Let \(B\) denote the contribution of unmarked dates to \(R_3\)
on any given interval. Then \(B<0.0102\). On those with \(p_4<s/10\),
\(y_3-Q_3>s-H-0.8s>0.1s\), so the contribution is at most
\(10\eps/s\) by \eqref{eq:cost}. For the rest, sum the loss
to 0 over the entire suffix. Since 0 receives at most \(1+\delta\)
before the loss and at least \(-1200\eps\) in expectation,
\[
     k\sum_t\omega_t p_{3t}p_{4t}\le1+\delta+1200\eps .
\]
Thus dates with \(p_4\ge s/10\) contribute at most
\(10(1+\delta+1200\eps)/(ks)\) to \(R_3\).
\end{enumerate}

\begin{lemma}\label{lem:marks}
On any interval from a marked date through another marked date
with \(y_1\ge 0.01\) throughout, \(R_3\le r+1.6B\).
The bound also holds for a single mark.
\end{lemma}
\begin{proof}
Charge the last mark separately, at most \(0.3r\).
On the interval excluding it, the starting and terminal payoff
vectors \(Y,Z\) both have third coordinates at most \(s\)
and fourth coordinates below \(r\). In this proof all \(R_i,B\)
and \(T\) refer to that shortened interval. We have \(R_1\le200\eps\)
by \eqref{eq:cost} and \(y_1-Q_1\ge0.01-H\).
Whenever using a subinterval below, retain the original weights.
Thus a starting label is multiplied by its reach from the original start.

First consider a final part on which every input has \(x_2>s\).
Its contribution to \(R_2\) is at most \(10^{-11}/s\).
From the first mark there through the end, \eqref{eq:joint}
for 4 gives
\[
 4(1-H)\sum\omega_t p_{3t}
       \le r+10^{-11}/s+303\eps .
\]
Here the left endpoint has fourth coordinate below \(r\), and
the terminal fourth coordinate is at least \(-\eps\).
Before that first mark only unmarked contributions occur.
The final part therefore contributes at most \(0.26r+B\)
to \(R_3\). This covers the case of no mark on the part as well.

If the whole interval is such a part we are done. Otherwise start
the part immediately after the last date with \(x_2\le s\).
Its starting second payoff is at most \(s\). The lower bound in
\eqref{eq:joint} for 2 gives, even for the empty part,
\[
               T Z_2\le s+0.26r+B+\beta+301\eps\le0.34r+B .
\]
Summing over the whole shortened interval gives
\begin{align}
 0.999 R_3 &\le0.35r+B+0.25R_4+1.01R_0,              \label{eq:ma}\\
 3.99R_4+20R_0&\le0.07r+R_2,                       \label{eq:mb}\\
 0.999 R_2&\le1.01r+1.01R_4+4R_3+2R_0.              \label{eq:mc}
\end{align}
For \eqref{eq:ma}, use \eqref{eq:joint} for 2 with
\(Y_2\ge-\beta\), the bound on \(TZ_2\), and
\eqref{eq:charge2}. For \eqref{eq:mb} use the third row with
\(Y_3\le s\) and \(Z_3\ge-\eps\).
For \eqref{eq:mc} multiply \(y_4=W_4+e_4\) by \(1-p_4\) to give
the terminal coefficient \(J\). In moving the negative term
\(-(1-h)(1-p_4)p_2\) across the inequality, use
\((1-h)p_2p_4\le p_4\). Also \(TZ_4\le r\),
\(Y_4\ge-\eps\), and \(\sum\omega_t p_{4t}y_{4t}\le HR_4+\eps\)
by \eqref{eq:cost}. Thus before rounding we have
\[
 (1-H)R_2\le r+(1+H)R_4+4R_3+2R_0+703\eps,
\]
where \(2R_1\le400\eps\) and the remaining errors cost at most
\(303\eps\).

Combining \eqref{eq:mb} and \eqref{eq:mc} gives
\(2.97R_4+17.9R_0\le1.08r+4R_3\).
Multiplying by \(0.085\) covers the last two terms
in \eqref{eq:ma}. Hence \(R_3\le0.7r+1.6B\) on the
shortened interval, proving the claim.
\end{proof}

\begin{lemma}\label{lem:rare}
From every starting date, the probability that player 3 participates
in first absorption is less than \(0.07\).
\end{lemma}
\begin{proof}
On a finite interval group the marks in chronological order, starting
a new group whenever a date with \(y_1<0.01\) intervenes.
Each group's interval runs from its first mark through its last.
At a first mark the payoff to 1 exceeds \(1.88\).
At an intervening low date it is below \(0.01\).
Every receipt to 1 is at most 6. Thus the joint survival probability
\(w\) from the first mark to that low date satisfies
\(1.88<6(1-w)+0.01w\), whence \(w<0.69\).
The sum of the reaches of the first marks of all groups is below 3.25.
Apply Lemma~\ref{lem:marks} to each group and weight by its starting
reach. The unmarked contributions, including those outside the groups,
are counted with coefficient at most 1.6. The total is at most
\(3.25r+1.6(0.0102)<0.07\). Increase the interval to the whole suffix.
\end{proof}

\subsection{The contradiction}\label{sec:conclude}

Let \(R_i\) now refer to first absorption on a whole suffix.
An exit by \(i\) alone means the effective coalition \(\{i\}\).
Put \(a_j=\one_{\{j\in S\}}\). For each effective coalition \(S\ne\varnothing\),
\begin{equation}\label{eq:certificate}
 60r_2(S)-2r_3(S)-5r_4(S)+87a_3+60\one_{S=\{0,2\}}\ \ge\ 7 .
\end{equation}
To find the coefficients, require equality on each of the four
singleton columns of \(A\). Normalizing the right side to 7 gives
the first four coefficients. The last term covers the possible shortfall
of \(\lambda\) below 1.
If 0 participates the left side is at least \(60-40-10=10\). If 0 and 3 are absent,
substitution gives
\[
  7(a_1+a_2+a_4)+a_4(10a_1-5a_2)\ge7.
\]
If 3 participates without 0 or 4, the expression is
\(7+5a_1+5a_2\). If 3 and 4 participate without 0, it is
\(26+15a_1\).

From any cut the probability of the effective coalition \(\{0,2\}\)
is at most \(\sum_t\omega_t h_t p_{2t}\le H R_2\le H\).
Taking expectations and using Lemma~\ref{lem:rare} and
\eqref{eq:lower} gives
\[
             x_2\ge(7-87\cdot0.07-7\eps)/60-H>0.015 .
\]
It follows from \eqref{eq:charge2} that \(R_2<0.001\) on every suffix.

An exit by 4 alone has probability at most \((6+\eps)/7\),
since player 1 gets \(-1\) then and at most 6 otherwise.
Sum the fourth row of \eqref{eq:joint}, retaining
\(2h+(1-h)(2p_1+4p_3)-p_2\). The negative part of the extra
continuation term costs at most \(\eps\), and \eqref{eq:cost}
bounds the negative part of the errors by \(\eps\). Thus
\[
 x_4\ge 2\Prob(0,1\text{ or }3\text{ participates})-R_2-2\eps>0.28 .
\]
The complementary event requires 4 alone or participation by 2.
Hence \(R_4<0.001\) by \(y_4-Q_4>0.28-H\) and \eqref{eq:cost}.

An exit by 1 alone has probability at most \((20+\eps)/21\), using
player 3. The same summation of the first row, retaining
\(2h+2(1-h)p_3-p_4\), gives
\[
 x_1\ge 2\Prob(0\text{ or }3\text{ participates})-R_4-2\eps>0.09 ,
\]
since the complement requires 1 alone or participation by 2 or 4.
This lower bound uses the return to waiting even on dates when 1
could join 0. It follows that \(R_1<0.001\) as well.
Now 0 must quit alone with probability above \(0.927\) from every cut.
Players 1--4 then receive more than \(1/2\) in expectation since
none ever receives less than \(-2\).
This contradicts \eqref{eq:small} and proves the lower bound.

Changing every scalar receipt by at most \(\xi\), including perpetual
payoffs, changes every prescribed or deviating payoff by at most
\(\xi\). Thus \(D_*\) moves by at most \(2\xi\), proving robustness
in the failure interval. \hfill\(\square\)

\clearpage

\section*{Use of AI tools}
\noindent
I used OpenAI Codex to develop and draft proofs and counterexamples, write and run computational checks, review the literature, and draft and typeset this paper and its supplement. Separate Codex sessions also examined the arguments for mathematical errors. I used Anthropic's Claude for exploratory calculations and literature searches. I take responsibility for the contents of both documents.


\begin{thebibliography}{99}
\small
\bibitem[Ashkenazi-Golan et al.(2024)]{akrs24}
Ashkenazi-Golan, G., I. Krasikov, C. Rainer and E. Solan (2024).
\doi{10.1007/s10107-022-01807-6}{Absorption paths and equilibria in quitting games}.
\emph{Mathematical Programming} \textbf{203}, 735--762.

\bibitem[Ashkenazi-Golan et al.(2026)]{akrs26}
Ashkenazi-Golan, G., I. Krasikov, C. Rainer and E. Solan (2026).
\doi{10.1007/s00182-026-00982-6}{The APS approach for undiscounted quitting games}.
\emph{International Journal of Game Theory} \textbf{55}, article 19.

\bibitem[Cowgill(2026)]{cowgill}
Cowgill, B. (2026).
\href{https://github.com/bocowgill/planar-quitting-games/blob/08c9bed3bab33a086b2aa72d54e2ca0d4a0fddd9/PROOF.md}{Uniform Nash payoff in quitting games with planar singleton rewards}.
Public proof notes, \emph{planar-quitting-games}, revision \texttt{08c9bed}.

\bibitem[Flesch et al.(1997)]{ftv97}
Flesch, J., F. Thuijsman and K. Vrieze (1997).
\doi{10.1007/BF01263273}{Cyclic Markov equilibria in stochastic games}.
\emph{International Journal of Game Theory} \textbf{26}, 303--314.

\bibitem[Lehrer and Sorin(1998)]{ls98}
Lehrer, E. and S. Sorin (1998).
\doi{10.1007/s001820050069}{\(\eps\)-Consistent equilibrium in repeated games}.
\emph{International Journal of Game Theory} \textbf{27}, 231--244.

\bibitem[Moustakas(2026a)]{moustakas}
Moustakas, D. (2026a).
\href{https://hexagonmath.org/pdf/2612.02177v1}{Approximate Nash equilibria in quitting games}.
Preprint, Hexagon 2612.02177v1.

\bibitem[Moustakas(2026b)]{recurrence}
Moustakas, D. (2026b).
\href{https://hexagonmath.org/pdf/2612.02549}{Topological recurrence and approximate equilibria in absorbing games}.
Preprint, Hexagon 2612.02549v1.

\bibitem[Otte(2026)]{otte}
Otte, W.~M. (2026).
\href{https://hexagonmath.org/pdf/2612.02039v1}{Periodic approximate equilibria in \(n\)-player quitting games}.
Preprint, Hexagon 2612.02039v1.

\bibitem[Outerelo and Ruiz(2009)]{outerelo}
Outerelo, E. and J.~M. Ruiz (2009).
\doi{10.1090/gsm/108}{\emph{Mapping Degree Theory}}.
Graduate Studies in Mathematics 108. American Mathematical Society.

\bibitem[Rassias(2021)]{rassias}
Rassias, M.~Th. (2021).
\doi{10.4171/MAG/38}{Solved and unsolved problems}.
\emph{European Mathematical Society Magazine} \textbf{121}, 58--67.
See \href{https://euromathsoc.org/magazine/articles/38}{Problem~251* by E.~Solan}.

\bibitem[Rosenberg et al.(2001)]{rsv01}
Rosenberg, D., E. Solan and N. Vieille (2001).
\doi{10.1007/PL00008766}{Stopping games with randomized strategies}.
\emph{Probability Theory and Related Fields} \textbf{119}, 433--451.

\bibitem[Simon(2012)]{simon12}
Simon, R.~S. (2012).
\doi{10.1287/moor.1110.0524}{A topological approach to quitting games}.
\emph{Mathematics of Operations Research} \textbf{37}, 180--195.

\bibitem[Solan(1999)]{solan99}
Solan, E. (1999).
\doi{10.1287/moor.24.3.669}{Three-player absorbing games}.
\emph{Mathematics of Operations Research} \textbf{24}, 669--698.

\bibitem[Solan(2001)]{solan01}
Solan, E. (2001).
\doi{10.1142/s0219198901000488}{The dynamics of the Nash correspondence and \(n\)-player stochastic games}.
\emph{International Game Theory Review} \textbf{3}, 291--299.

\bibitem[Solan and Solan(2020)]{ss20}
Solan, E. and O.~N. Solan (2020).
\doi{10.1287/moor.2019.0996}{Quitting games and linear complementarity problems}.
\emph{Mathematics of Operations Research} \textbf{45}, 434--454.
\href{https://arxiv.org/abs/1707.02598v1}{Earlier version, arXiv:1707.02598v1}.

\bibitem[Solan and Vieille(2001)]{sv01}
Solan, E. and N. Vieille (2001).
\doi{10.1287/moor.26.2.265.10549}{Quitting games}.
\emph{Mathematics of Operations Research} \textbf{26}, 265--285.

\bibitem[Vrieze and Thuijsman(1989)]{vt89}
Vrieze, O.~J. and F. Thuijsman (1989).
\doi{10.1007/BF01254293}{On equilibria in repeated games with absorbing states}.
\emph{International Journal of Game Theory} \textbf{18}, 293--310.
\end{thebibliography}
\end{document}

\thispagestyle{empty}
\begin{center}
 {\fontsize{21}{24}\selectfont\bfseries Further payoff conditions in quitting games\par}
 \medskip
 {\itshape Supplement to Subgame perfect equilibria in finite quitting games\par}
 \vspace{6pt}{\large\PaperAuthors\par}
 \vspace{2pt}{\normalsize Universidad Cat\'olica del Uruguay\par}
 \vspace{5pt}{\small\PaperDate\par}
\end{center}
\noindent
Theorem~2 of the paper fixes the own solo and perpetual payoffs
and varies the other receipts. Here we also study the converse
exercise. For a fixed table of exit payoffs, which perpetual vectors
allow subgame-perfect approximation? Propositions~S2 and~S3 reduce
universal existence for that table to one test vector. Propositions~S1
and~S4 give the two sufficient conditions in Section~4.6 of the paper.
Proposition~S5 determines the interval of failure in the example and
bounds regret near both endpoints. The main theorems of the paper
do not depend on this supplement.

\section{A test based on participation incentives}\label{sec:linear}

Use the notation and normalization of the paper. Each player gets zero from quitting alone and every exit payoff lies in \([-1,1]\). The perpetual payoff \(c\) is unrestricted. We consider the case left by the first reductions in Section~4 of the paper,
\[
 \varnothing\ne H=\{j:A_j\ge0\}\ne I,\qquad
 A_{jk}\ge a_H>0 \quad(j\in H,\ k\ne j).
\]
Here \(A_{jk}\) is the payoff to \(j\) if \(k\) quits alone. Several rivals quitting together may hurt \(j\) even when each alone would help. The test uses each rival's willingness to take part in such an exit.

\begin{proposition}\label{prop:lp}
Suppose there are numbers
\[
 v_i\ge0,\quad v_j\ge1\ (j\in H),\quad
 0\le\beta_i\le v_i,\quad 0\le b_{ik}\le v_k\ (k\ne i)
\]
such that for every \(i\) and every nonempty \(S\subseteq I\),
\begin{equation}\label{eq:linear}
\begin{aligned}
 \beta_i r_i(S\setminus\{i\})+(v_i-\beta_i)r_i(S\cup\{i\})
  &\ \ge\!
 \sum_{k\in S\setminus\{i\}}\! b_{ik}
 \big[r_k(S)-r_k(S\setminus\{k\})\big].
\end{aligned}
\end{equation}
Use \(r(\varnothing)=0\) only in these inequalities. For every \(\eps>0\) one periodic profile is a subgame-perfect \(\eps\)-equilibrium in independent strategies for all \(c\) simultaneously.
\end{proposition}

For the first test in Section~4.6 of the paper, set \(v_j=1\) and
\(\beta_j=\alpha_j\) for \(j\in H\), with every other coefficient zero.
For each such \(j\), put \(T=S\setminus\{j\}\). If \(T\ne\varnothing\),
\eqref{eq:linear} is precisely the inequality for the fixed mixture.
If \(T=\varnothing\), both terms on the left vanish. All other inequalities
are identities.

For a case that uses another player's incentives, suppose \(H=\{j\}\) and \(k\ne j\) receives a nonnegative payoff whenever \(k\) quits. It suffices that, for some \(\lambda\ge0\) and all nonempty \(S\),
\[
 r_j(S\setminus\{j\})\ \ge\
 \lambda\,\mathbf 1_{\{k\in S\}}[r_k(S)-r_k(S\setminus\{k\})].
\]
Indeed, take \(v_j=\beta_j=1\), \(v_k=\max\{1,\lambda\}\), \(b_{jk}=\lambda\), and all other coefficients zero. This allows a negative payoff to \(j\) on an event in which \(k\) would lose by joining. When \(k\) would gain by joining, \(j\)'s receipt must cover the corresponding multiple of the gain.

The test uses only the payoffs upon exit. Infeasibility leaves the existence question undecided. We prove Proposition~\ref{prop:lp} in the next two sections.

\clearpage
\section{What a negative payoff would force}\label{sec:path}

For \(0\le s<a_H\), let \(B_s\) consist of points in \([-1,1]^n\) with \(x_j\ge s\) for all \(j\in H\). Write \(P_s\) for the map on the cube that raises those coordinates to \(s\) whenever they are smaller. Put \(F_p^s=P_s\circ G_p\). We first use \(s=0\).

Consider all infinite sequences \(x_t\in B_0,\ p_t\in[0,1]^n\) such that
\[
 x_t=F^0_{p_t}(x_{t+1}),\qquad
 p_t\text{ is a one-stage Nash equilibrium at }x_{t+1}.
\]
The action comparison uses the actual scores \(Q_i(p_t)\) and \(W_i(x_{t+1},p_t)\). We impose the floor only after computing the payoffs. The set of sequences is nonempty by taking everyone to wait at a constant nonnegative vector. It is compact by the closed comparisons and compactness of a countable product. It is closed under taking tails.

Fix one date, suppress \(t\) and set \(x=x_{t+1}\), \(y=G_p(x)\). Taking expectations of \eqref{eq:linear} gives
\[
 \beta_i W_i(0,p)+(v_i-\beta_i)Q_i(p)
 \ \ge\ \sum_{k\ne i} b_{ik}p_k[Q_k(p)-W_k(0,p)].
\]
The empty event contributes zero on both sides. On the right, independence lets us factor out the probability that \(k\) quits. When \(p_k>0\), the difference in brackets is at least \(O_k x_k\), since \(Q_k\ge W_k(x,p)\). As \(y_i=\max\{Q_i,W_i(x,p)\}\), we obtain
\begin{equation}\label{eq:path}
 v_i y_i\ \ge\ \beta_i O_i x_i+\sum_{k\ne i} b_{ik}p_k O_k x_k .
\end{equation}

Let \(\Delta\) be the maximum of \(v_i(-x_{1,i})_+\) over all these sequences and all \(i\), where \(z_+=\max\{0,z\}\). The same bound holds at every date. If \(\Delta=0\), \eqref{eq:path} and the coefficient bounds imply \(y_j\ge0\) for each \(j\in H\). Thus the floor makes no change anywhere on any such sequence.

Suppose \(\Delta>0\) and choose a sequence and \(i\) attaining it. At the first date \(x_{1,i}=y_i<0\), since a negative coordinate was left unchanged. Also \(m_i>0\), because \(y_i\ge Q_i\ge-m_i\). By \eqref{eq:path},
\[
 \Delta\le \Delta\left(O_i+\sum_{k\ne i}p_kO_k\right)\le \Delta.
\]
Indeed the events that \(k\ne i\) quits alone are disjoint and require an opposing quit. Equality forces exactly one positive rate, that of some \(k\ne i\). Two positive rates would give positive probability to a joint exit involving an opponent. Equality also requires \(v_k(-x_k)=\Delta\), so \(k\) strictly prefers quitting alone to continuing. Thus \(p_k=1\).

Every singleton column is nonnegative on \(H\). Hence \(x_1=A_k\). At date two the maximum is attained by \(k\), so the argument repeats. The result is a sequence of sure solo exits with successive players distinct. At the first repetition of a player, repeat the segment from that player's first occurrence up to, but excluding, the second. Each comparison is preserved because the payoff at the repeated player is the same singleton column. Within two dates every player faces a sure quit by a rival. The comparisons therefore give an exact subgame-perfect equilibrium for every \(c\), completing this case.

\clearpage
\section{Removing the floor}\label{sec:floor}

Assume now \(\Delta=0\). For small \(s>0\) take \(\theta=s,\ \alpha=s^2\) in comparison (3) of the paper. The proofs of Lemmas~1 and~2 in the paper give periodic probabilities \(p_t\) and auxiliary values \(x_t\in B_s\) with positive absorption per period, satisfying
\[
 x_t=F_{p_t}^s(x_{t+1}),\qquad
 p_t\text{ passes (3) at }x_{t+1}\text{ with error }\alpha .
\]
Here are the changes to Appendix~A of the paper. In the adaptation of
\href{https://hexagonmath.org/pdf/2612.02039v1\#page=13}{Otte (2026, Section~3)},
use the box \(B_s\) and the output \(F_p^s\), of Lipschitz constant at most \(1-q(p)\). The action comparisons are unchanged. In Lemma~5 take \(\eta=s^2/3\) and the threshold \(a=\eta/4\), so \(a<s<a_H\). The set \(E\) meets the box since \(I\setminus H\ne\varnothing\). Each required solo segment stays in the box because its owner lies outside \(H\) and pays at least \(a_H\) to every player in \(H\) when quitting alone. Thus \(F_p^s=G_p\) on these segments and at idle. Elsewhere the degree proof uses only continuity of the output and the decrease in (14). This gives Lemma~1. In Lemma~2 the block map contracts with constant at most \(e^{-1}\), which suffices for the same fixed point estimate. The values still include the floor.

\paragraph{Size of the correction.}
Put \(e_t=x_t-G_{p_t}(x_{t+1})\) and \(m_*=\min_i m_i\) at a given date. We claim
\begin{equation}\label{eq:err}
 0\le e_{t,i}\le\delta_s\,m_*(p_t)\quad\text{for all }t,i,\qquad \delta_s\to0.
\end{equation}
For \(j\in H\), the probability of at least two opposing quits is at most \(\binom{n-1}{2}m_*m_j\). Indeed, a maximal-rate player \(\ell\) has \(m_\ell=m_*\). Each opposing pair includes someone other than \(\ell\), whose rate is at most \(m_*\). Both rates are at most \(m_j\). Choose \(\kappa>0\) so that \((1+a_H)\binom{n-1}{2}\kappa\le a_H/2\). For \(m_*\le\kappa\), the singleton bound and \(r_j(S)\ge-1\) give
\[
 W_j\ge O_j x_{t+1,j}+(a_H/2)m_j\ge s+(a_H/2-s)m_j .
\]
If \(p_j>0\), (3) gives \(W_j\le Q_j+\alpha\le m_j+\alpha\), hence \(m_j\ge s/2\). Then \(G_{p_t}(x_{t+1})_j\ge W_j-\alpha\ge s\) for small \(s\). For \(p_j=0\) this follows directly. No correction occurs in this range.

For \(m_*\ge\kappa\) the corrections vanish uniformly as \(s\downarrow0\). Otherwise shift an offending date to the start and extract a convergent subsequence of entire paths in the product topology. By continuity and the closed comparisons the limit is a sequence of Section~\ref{sec:path} with a positive correction, contrary to \(\Delta=0\). This proves \eqref{eq:err}.

\paragraph{Deviations.}
Use \(h_t,O_t,m_t,u_t,d_t\) from the proof of Lemma~3, with the auxiliary \(x_t\). For \(j\in H\) we have \(m_t\ge s/2\) whenever \(h_t>0\), so \(\sum u_th_t\le 2/s\). For \(j\notin H\), choose \(A_{ij}=-a_j<0\). Inequality (5) gains \(\delta_s m_t\) on its right, (6) is unchanged, and the rival's lower bound still holds since \(x_t\ge G_{p_t}(x_{t+1})\). Thus (7) becomes
\[
 \big(sa_j/(1+s)-s^2\big)h_t\le O_t d_{t+1}-d_t+(5+2\delta_s)m_t .
\]
Multiplying by \(u_t\) and summing gives \(\sum u_t h_t=O(1/s)\). As in Lemma~3, periodicity and positive absorption then give \(u_t\to0\) for every player.

Actual payoffs are within \(\delta_s\) of the auxiliary ones. Indeed, sum \eqref{eq:err} with joint reach probabilities and use \(m_*\le q\). Since the correction is nonnegative, the deviation calculation in Proposition~1 of the paper bounds the gain over the auxiliary value by \(s/4+s^2(1+\sum u_t h_t)\). With the extra \(\delta_s\), this tends to zero at every phase, even for never quitting. This proves Proposition~\ref{prop:lp}.\hfill\(\square\)

\clearpage
\section{How the perpetual payoff matters}\label{sec:perpetual}

For any game with own solo receipts zero and \(n\ge2\), let \(D(c)\) denote the infimum over all profiles of the supremum of deviation gains over all players and starting dates. Thus \(D(c)\)
is \(D_*(G)\) in the paper with nonempty receipts fixed. No size
normalization is needed in this section. Let \(\Gamma\) be the infimum restricted to periodic profiles in which at least two distinct players quit with positive probability somewhere in the period. They may do so on different dates. Each player's opponents then eventually quit almost surely, so \(\Gamma\) is independent of \(c\). Put
\[
 b_j=\min_{0\le h\le1}\ \max_{i\ne j}\big[h\,r_i(\{i,j\})-A_{ij}\big]_+ .
\]
\begin{proposition}\label{prop:identity}
For every perpetual payoff vector,
\begin{equation}\label{eq:id}
 D(c)=\min\left\{\Gamma,\ \max_i(-c_i)_+,\ \min_j\max\{(c_j)_+,b_j\}\right\}.
\end{equation}
\end{proposition}
\begin{proof}
The three terms are upper bounds. The first follows by restriction, and the second by everyone waiting. For the third, let only \(j\) quit, with stationary rate \(h>0\). The prescribed payoff is \(A_j\). Player \(j\) can gain \((c_j)_+\) by choosing the better of waiting forever and quitting. A rival's best gain is the positive part of the immediate advantage in the formula for \(b_j\). If the minimizer is zero, use positive rates tending to zero.

Conversely, let an arbitrary profile have worst gain \(z\). If some tail has a positive probability of perpetual play, the probability of any exit from a sufficiently late date tends to zero, by the positive infinite survival product. Hence the payoffs tend to \(c\), and immediate quitting pays asymptotically zero. It follows that \(\max_i(-c_i)_+\le z\).

Now suppose every tail absorbs almost surely. If from some date the opponents of \(j\) have a positive chance of never quitting, on late tails their chance of ever quitting tends to zero. Prescribed payoffs tend to \(A_j\) and waiting forever yields \(j\) a payoff tending to \(c_j\). Take a subsequence along which \(j\)'s current rate tends to \(h\). Each rival's immediate quit then gives a payoff tending to \(h\,r_i(\{i,j\})\). Thus \(\max\{(c_j)_+,b_j\}\le z\).

In the remaining case every player's opponents eventually quit from every date almost surely. As \href{https://doi.org/10.1287/moor.26.2.265.10549}{Solan and Vieille (2001, Example~2)} show, repeating a segment can increase regret. We control this risk by tracking best responses as well as prescribed payoffs, following \href{https://hexagonmath.org/pdf/2612.02039v1\#page=11}{Otte (2026, Section~2)}.

Mark successive cuts far enough apart that each player's opponents have survival at most \(1/2\) between marks. Record the prescribed values and the best deviation values at each cut. Both vectors are bounded. For any \(\xi>0\), two marks have both vectors within \(\xi\) in sup norm.

On the intervening block the prescription map has Lipschitz constant at most \(1/2\). For each player, the best response map with terminal best value \(w\) has the form
\[
 w\longmapsto\max\{C,L+u w\}.
\]
Here \(C\) is the best stop in the block, \(L\) the unconditional contribution from opposing exits when waiting through it, and \(u\le1/2\) the opponents' survival. Splitting at the terminal cut is valid for suprema, even when a best response is unattained. On repetition, both maps have the actual values as their unique fixed points. Each moves its old terminal value by at most \(\xi\) in one application, so the fixed points are within \(2\xi\) of the old terminal values. All suffix maps are nonexpansive. Hence the gain at every phase is at most \(z+4\xi\). At least two distinct players participate by the survival bounds. Letting \(\xi\downarrow0\) yields \(\Gamma\le z\).
\end{proof}

\clearpage
\section{One test vector for each table}\label{sec:one}

Keep the payoffs \(r(S)\) fixed at every nonempty \(S\). If all off-diagonal singleton payoffs are strictly positive, Section~4 of the paper already gives existence for every \(c\). Otherwise set
\[
 U=\{j:b_j=0,\ A_{jk}>0\text{ for every } k\ne j\},\qquad
 \widehat c_j=\begin{cases}1&j\in U,\\-1&j\notin U.\end{cases}
\]
The set \(U\) is proper since some player receives a nonpositive payoff when a rival quits alone.

\begin{proposition}\label{prop:one}
If at least one off-diagonal singleton payoff is nonpositive, then
\[
 \big[D(c)=0\text{ for all }c\big]\quad\Longleftrightarrow\quad
 D(\widehat c)=0\quad\Longleftrightarrow\quad\Gamma=0.
\]
If \(\Gamma>0\), then \(D(c)>0\) exactly when some \(c_i<0\) and every \(j\in U\) satisfies \(c_j>0\).
\end{proposition}
\begin{proof}
To compare \(\Gamma\) and \(b_j\), normalize the nonempty receipts to \([-1,1]\). This scales \(\Gamma\) and every \(b_j\) by the same positive factor. If \(A_{jk}\le0\) for some rival \(k\), then \(\Gamma\le b_j\).
Use the coupling in Section~4.1 of the paper, following Solan and
Solan (2020, Lemma~2.2 in the \href{https://arxiv.org/abs/1707.02598v1}{arXiv version}).
Give \(j\) rate \(h>0\) and add \(k\) at rate \(\nu>0\). The probability
that \(k\) quits no later than \(j\) is at most \(\nu/h\), changing
prescribed payoffs and any rival's deviation payoff by at most
\(2\nu/h\). Player \(j\) can earn at most \(\nu\) by deviating since
an earlier solo exit by \(k\) pays at most zero. Let \(\nu/h\to0\)
as \(h\) tends to a minimizer for \(b_j\).

If \(\Gamma>0\), this bound implies \(U=\{j:b_j=0\}\).
Equation~\eqref{eq:id} now gives the stated characterization of
failure. In particular \(D(\widehat c)>0\) because \(U\ne I\).
Conversely \(\Gamma=0\) gives \(D(c)=0\) for all \(c\) by \eqref{eq:id}.
\end{proof}

\paragraph{The example in Appendix C of the paper.}
Use the original units of the table in Section~C.2, take
\(0\le d\le1/200\), and include the additional players of Section~C.1
if \(n>5\). Player~0 has a strictly positive row and column off the
diagonal. Players 1--4 each have a negative entry in their row. An
additional player receives \(2(n-5)\) at every opposing solo exit.
For each additional player \(j\), player 4 earns \(-1\) at \(j\)'s
solo exit and zero by joining it, so \(b_j\ge1\).
Thus \(U=\{0\}\) since \(b_0=0\) by taking \(h=0\).
The test vector is \(\widehat c=(1,-1,\ldots,-1)\).
In the interval \(0<\lambda<1+d\), Proposition~3 of the paper
gives \(D(\widehat c)>0\). Failure then occurs exactly when
\(c_0>0\) and \(c_i<0\) for at least one rival. This remains true
after any positive rescaling of the nonempty receipts alone, since
\(\Gamma\) and every \(b_j\) scale by the same factor.

For five players fix \(d=1/200\) and change only
\(\lambda=r_2(\{0,2\})\). Proposition~\ref{prop:window} below
shows that \(D(\widehat c)>0\) exactly for \(0<\lambda<1.005\).

The linear test fails even when \(\lambda\le0\), where the joining
condition in Section~4.6 gives existence. Indeed, apply \eqref{eq:linear}
to player~0 in the original units. On \(\{3,4\}\) the gains from joining
are \(4,-4\) in that order, and on \(\{2,4\}\) they are \(0,1\).
Since \(b_{03}\ge0\), this requires
\[
    \frac{10^6-1.01}{4}\,v_0\le b_{04}\le 1.01\,v_0,
\]
which contradicts \(v_0\ge1\).

\clearpage
\section{When joining can reduce a loss}\label{sec:low}

We prove the second sufficient condition in Section~4.6 of the paper.
It allows a simultaneous exit to hurt player 0 even when every
opposing solo exit benefits 0.

\begin{proposition}\label{thm:positive}
Let there be at least two players and center the own solo payoffs at zero. Suppose that, for a designated
player 0, every rival \(i\) satisfies
\[
 r_i(\{0\})>0,\qquad r_0(\{i\})>0,\qquad
 r_j(\{i\})<0\ \text{for some } j\notin\{0,i\}.
\]
Suppose 0 weakly prefers joining every nonempty set of rivals to
letting it quit without 0. For each rival \(i\), assume either
\[
 r_i(\{0,i\})\le0
 \quad\text{or}\quad
 \left\{
 \begin{array}{l}
 r_i(\{0,i\})\le r_i(\{0\}),\\
 r_i(S)\ge0\ \text{for every }S\text{ containing }i .
 \end{array}\right.
\]
Then for every \(\eps>0\) there is one independent periodic
subgame-perfect \(\eps\)-equilibrium valid for every perpetual
payoff vector.
\end{proposition}

\noindent
In the example of Appendix C, 0 gains \(\delta=1/100\) from joining.
When \(\lambda\le0\), player 2 and all additional players satisfy
the first alternative. Players 1, 3 and 4 satisfy the second.
Each additional player's solo exit hurts 4.

The difficulty is that a date with a negative value for 0 can occur
in a sequence of one-date equilibria. One might offer 0 the option to
quit on the previous date. If a rival also has a negative continuation,
that rival may want to join a partial offer. We will change the
comparison used to select a row precisely where this problem arises.
The proof uses the component argument of \href{https://hexagonmath.org/pdf/2612.02039v1\#page=13}{Otte (2026, Section~3)}.
We include the argument since the comparison and the function that
decreases are different here.

\subsection{A function decreasing along accurate comparisons}

We work with the actual players throughout this proof. Rescale the
nonempty receipts to \([-1,1]\), write \(A_j=r(\{j\})\),
\(b=A_0\), and take continuations in \(K=[-1,1]^n\).
At a product row \(p\), let \(q\) be the probability of any quit,
\(m_i\) the probability of an opposing quit for \(i\), and
\(m_*=\min_i m_i\). For input \(x\), write \(Q_i,W_i\) for the
quit and wait scores and \(y=G_p(x)\) for the true output.
Thus \(y_i=p_i Q_i+(1-p_i)W_i\). In the sup norm put
\[
 w=m_*+\|y-x\|,\qquad
 D_W=\max_i\pos{W_i-y_i},\qquad D_Q=\max_i\pos{Q_i-y_i}.
\]

Suppose the infimum \(\Gamma\) over periods with at least two
participants is positive. Fix \(0<e<e'<\Gamma\).
We claim that some Lipschitz function \(P\) on \(K\) and some
finite \(T>0\) satisfy, for every row and input,
\begin{equation}\label{eq:price}
       P(y)\le P(x)-w+T\max\{D_W,D_Q-e,0\}.
\end{equation}

For a finite list \(X\) ending at terminal \(x\), evaluate the
prescribed values by backward recursion. Let \(C_x(X)\) be the sum
of \(w\) over its rows. Write \(D_x(X)\) for the largest of zero
and the following gains over all players and nonempty suffixes.
Include the gain from waiting through the suffix, and the gain from
every deterministic stop within it less \(e\). Survival to the
terminal pays \(x\) also to a deviator. Both quantities are zero
for the empty list.

The lists with \(D_x(X)\le e'-e\) have uniformly bounded cost.
Indeed for any player \(i\), separating the event of an opposing
exit gives
\[
 \|y-x\|\le q\|x-A_i\|+2m_i,\qquad
 \|y-A_i\|\le(1-q)\|x-A_i\|+2m_i.
\]
Combining and telescoping gives \(\sum w\le2+5\sum m_i\) on
any segment. Mark a cut whenever seven further units of cost accrue.
Between such cuts joint survival and each opposing survival are at
most \(\exp(-1)\). Since \(w\le3\), unbounded cost gives arbitrarily
many cuts. At two of them both prescribed values and best deviation
values must be arbitrarily close, by compactness. In these labels the best deviation value is the true maximum over
stops and passing, computed without subtracting any allowance. Repeating
the intervening segment gives regret at most \(e'+o(1)\) at every
phase, by the contraction calculation in the proof of Proposition~\ref{prop:identity}
with factor \(\exp(-1)\). This contradicts the definition of
\(\Gamma\).

Let \(M\) bound these costs, take \(T>(M+5)/(e'-e)\), and set
\[
 P(x)=\sup_X\{\min(C_x(X),M+4)-T D_x(X)\}.
\]
For a fixed list \(D_x(X)\) is 2-Lipschitz. The cost is 1-Lipschitz
since each displacement changes by at most \(q\) times the joint
survival on the following rows times the change in terminal value.
These coefficients sum to at most one. Thus \(P\) is Lipschitz
with constant \(C=1+2T\).

The empty list gives \(P\ge0\). A list within one unit of the
supremum at \(y\) must have \(D_y(X)\le e'-e\). Append the tested
row, changing the terminal from \(y\) to \(x\). All earlier prescribed
labels stay fixed and the cost increases by \(w\) without hitting
the cap. A player who would pass through the old list can now wait
through the last row or stop there. The added gain, after the
allowance on a stop, is at most \(\max\{D_W,D_Q-e,0\}\), also for
the new one-row suffix. Earlier stops have unchanged gains. Taking
the supremum proves \eqref{eq:price}.

\subsection{Choosing a row near the lower face}

We first bound the output when 0 quits surely. If all rivals wait,
the output is \(b\). Each rival weakly prefers waiting because
\(r_i(\{0,i\})\le b_i\) under either alternative of the proposition.
At input \(u\in K\), player 0 gets zero by quitting and \(u_0\)
by waiting. Thus \eqref{eq:price} gives
\[
 P(u)\ge P(b)+\|u-b\|-T\pos{u_0}.
\]
Now let the rivals play any Nash equilibrium of the one-date game
with \(p_0=1\). They may mix. Their comparisons and the output \(y\)
are independent of the input.
At input \(b\), player 0 weakly prefers joining every nonempty
opposing exit and is indifferent when no rival quits, since \(b_0=0\).
Hence \(D_W=D_Q=0\) there and \eqref{eq:price} gives
\[
 P(y)\le P(b)-m_*-\|y-b\|.
\]
If \(y_0\le0\), the first comparison at \(u=y\) forces \(y=b\).
Thus every such response satisfies \(y_0\ge0\) and \(P(y)\le P(b)\).

Put \(a=\min_{i\ne0}(A_i)_0>0\), \(b_*=\min_{i\ne0} b_i>0\),
and \(g(x)=\min_{i\ne0}x_i\). Take
\(0<\zeta<\min(e/4,b_*/8)\). For \(s>0\) small work on
\(K_s=\{x\in K:x_0\ge s\}\).
Use a continuous cutoff \(\chi(x)\), the product of two linear ramps.
The first equals 1 for \(x_0\le2s\) and 0 for \(x_0\ge3s\).
The second equals 1 for \(g(x)\le-\zeta/2\) and 0 for
\(g(x)\ge-\zeta/4\). All ramps below interpolate linearly between
the indicated values.

Keep the waiting scores and use the adjusted quit comparisons
\[
 \widetilde Q_0=Q_0+4s\chi(x),\qquad
 \widetilde Q_i=Q_i-s(1-p_0)p_i\quad(i\ne0).
\]
A root uses only optimal actions in these comparisons, holding \(p\)
fixed when comparing actions. The actual payoff map \(G_p\) is unchanged.
When \(\chi=1\), \(W_0-Q_0\le (1-m_0)x_0\le2s\), so 0 quits surely.
At \(p_0=1\) the rivals' comparisons are unadjusted, so the bounds
just proved apply to every root with \(p_0=1\).

For the degree argument use the continuous output
\[
  h=\operatorname{clip}_{[0,1]}(-y_0/s),\qquad
  z=(1-h)y+hb,\qquad
  F(x,p)=(\max(s,z_0),z_{-0}).
\]
At idle, meaning \(p=0\), we have \(F(x,0)=x\).
Let \(\psi(x)\) be the product of two ramps that equal 1 at \(x_0=s\)
and \(g(x)\le-\zeta\), respectively, and vanish at \(x_0\ge2s\)
and \(g(x)\ge-\zeta/2\), respectively. Define
\[
 \widehat P(x)=(1-\psi(x))P(x)+\psi(x)\big(P(b)+b_*/4\big).
\]
We will show, for sufficiently small fixed \(s>0\), that
\begin{equation}\label{eq:descent}
             \widehat P(F(x,p))<\widehat P(x)
             \qquad\text{at every nonidle root.}
\end{equation}

\subsection{Checking the decrease}

If \(\psi(x)>0\), then \(x_0\le2s\) and \(\|x-b\|\ge b_*\).
The solo comparison at \(u=x\) gives
\(P(x)\ge P(b)+b_*-2Ts>P(b)+b_*/4\) for small \(s\).
It follows that \(\widehat P(x)\ge P(b)+b_*/4\) wherever
\(\psi(x)>0\), and \(\widehat P\le P\) everywhere on \(K_s\).
Since \(\psi(x)>0\) implies \(\chi(x)=1\), every root here has
\(p_0=1\). The two comparisons give \(P(y)\le P(b)\) and \(y_0\ge0\).
Hence \(h=0\) and \(\|F-y\|\le s\). For \(Cs<b_*/4\),
\[
 \widehat P(F)\le P(F)\le P(y)+Cs\le P(b)+Cs<P(b)+b_*/4\le\widehat P(x).
\]

It remains to treat \(\psi(x)=0\). At a root,
\(D_Q\le s\) and \(D_W\le4s\chi(x)p_0\).
If \(\chi>0\), then \(\|x-b\|\ge b_*\) and
\[
 q\|x-b\|\le\|y-x\|+2m_0.
\]
If \(p_0\) is maximal then \(m_0=m_*\). Otherwise \(m_*\ge p_0\).
Either way \(\chi p_0\le2w/b_*\). Thus
\(P(y)\le P(x)-w/2\) for all sufficiently small \(s\).
A nonidle root has \(w>0\), since zero cost would require one
participant \(i\) with \(x=A_i\). For \(i=0\) this is outside \(K_s\).
For any other \(i\) the adjusted score for a solo quit at \(A_i\)
is strictly negative while waiting gives zero.

If \(y_0\ge s\), then \(F=y\) and we are done.
If \(y_0<s\) and \(g(z)\le-\zeta\), then \(g(y)\le-\zeta\)
because all the rival coordinates of \(b\) are positive.
The solo comparison at \(u=y\) gives \(P(y)\ge P(b)+b_*-Ts\).
Now \(\psi(F)=1\), so \(\widehat P(F)=P(b)+b_*/4<P(y)\).

Suppose instead \(y_0<s\) and \(g(z)>-\zeta\). We have \(P(z)\le P(y)\).
For \(h=0\) this is equality. For \(h>0\) apply \eqref{eq:price}
to a sole offer of 0 with probability \(h\) and input \(y\).
Player 0 has \(y_0<0\), gains nothing by waiting and gains at most
\(s\) by quitting. Each rival \(i\)'s stop gain is
\(h r_i(\{0,i\})-z_i\). Under the first alternative of
Proposition~\ref{thm:positive} this is at most \(\zeta\).
Under the second it is at most \(-(1-h)y_i\le s\), because
\(y_i\ge Q_i-s\ge-s\) at the original root. This proves the comparison.

It remains to pay for increasing \(z_0\) to \(s\).
For a small fixed \(\kappa>0\), if \(0<m_0\le\kappa\), the expected
receipt of 0 waiting conditional on an opposing exit is at least \(a/2\).
Indeed the probability of two or more opposing quits is at most \(m_0^2\).
Order the opponents and condition on the first successful quit in this
order. By independence the chance of another is at most \(m_0\).
Hence \(W_0\ge s\) when \(m_0\le\kappa\), including zero, and
\[
            s-z_0\le s-y_0\le4s\chi p_0\le8sw/b_*.
\]
When \(m_0>\kappa\), \(w\) is bounded away from zero uniformly
on this branch as \(s\downarrow0\). Otherwise take a limit with
\(w=0\) and \(m_0\ge\kappa\). Only one rival \(i\) quits with positive
probability, so \(x=y=A_i\), contradicting \(y_0\le0\) in the limit.
Here \(s-z_0\le2s\) by the definition of \(h\).
In both cases \(C\|F-z\|<w/2\) for small enough \(s\).
Using \(\widehat P\le P\) proves \eqref{eq:descent}.

\subsection{The degree contradiction}

Fix such an \(s<a\). As in Appendix~A.2 of the paper, let
\(\Pi\) project coordinatewise onto \([0,1]^n\).
For \(u\in(-1,2)^n\) set \(p=\Pi u\) and use the residual
\[
       f_x(u)=u-\Pi\big(p+\widetilde Q(x,p)-W(x,p)\big).
\]
At a zero \(u=p\), so the zeros are exactly the roots.
The total Brouwer degree modulo two is one by deforming
the subtracted map to a constant in the cube. Idle is a root only at
nonnegative inputs. At a strictly positive input it is isolated of
degree one, since every waiting comparison is strict there and the
residual near idle equals \(u\).

For a strict sublevel of \(\widehat P\) in \(K_s\), every root at an
input in that sublevel has its output in the sublevel by
\eqref{eq:descent}. Group the roots by the component containing the
output. Each group has a well-defined degree, locally constant in
the input. Indeed the components are relatively open and closed in
the sublevel, since the box is locally path connected. At a given
input the compact root set therefore splits into disjoint compact
groups. Isolate a group by an open neighborhood. Compactness and
continuity keep its boundary free of roots and preserve the grouping
for all nearby inputs, so homotopy invariance applies. In particular
each component has a constant degree for returns to itself.

Choose a small \(a_0\in(0,s)\). If \(x\in K_s\) is nonnegative and
\(x_j=\min_i x_i\le a_0\), then \(j\ne0\) since \(x_0\ge s\).
Consider \(p=t e_j,\ 0<t\le a_0/4\), a solo move by \(j\).
Its output equals \(F=G_p(x)=(1-t)x+tA_j\), since
\((A_j)_0\ge a>s\). Its cost is at least \(t\mu\) where
\[
                 \mu=\min_{j\ne0}\max_i[-(A_j)_i]_+>0.
\]
The waiting gain is at most \(ta_0\) and each stop gain is at most
\(2t\), by normalization and \(x\ge0\). Choose \(a_0\) with
\(T a_0<\mu/2\) and \(a_0<e\). Then \eqref{eq:price} gives a
drop of at least \(t\mu/2\), also for \(\widehat P\) since
\(\widehat P(x)=P(x)\) and \(\widehat P\le P\). This comparison
uses the entire solo segment, which need not consist of roots.

On \(\min_i x_i\ge a_0/2\), nonidle roots stay uniformly away from
idle by the strict waiting comparisons there. Compactness and
\eqref{eq:descent} give a uniform positive drop on those roots, if
there are any. Choose a level spacing smaller than that drop and
than \(a_0\mu/8\). Among the strict sublevels at integer multiples
of this spacing take the first with a component \(U\) of return
degree one meeting \(\min_i x_i\le a_0\). Such a level exists since
the whole box qualifies, and \(\widehat P\) is bounded.

Minimize \(\widehat P\) on the closure of \(U\). The minimum lies
in \(U\) since its relative boundary lies at the defining level.
There is a returning root at the minimum by the degree. Only idle
can return there, so the minimizing input is nonnegative. Its
smallest coordinate must exceed \(a_0\), by the solo segment just
constructed. Follow a path in \(U\) from this minimum to first
contact with \(\min_i x_i=a_0\), then follow that solo segment through
\(t=a_0/4\). Throughout the path all coordinates stay at least
\(a_0/2\), and the endpoint lies in the preceding strict sublevel
with coordinate \(j\) below \(a_0\).

Let \(V\) be the component of the preceding sublevel containing
this endpoint. Then \(V\subseteq U\). Along the path all nonidle
roots have outputs in the preceding strict sublevel by the choice
of spacing. Their degree into \(V\) stays constant by the same
isolation argument, separating idle uniformly. It starts at zero,
since no nonidle root at the minimum returns to \(U\). At the
endpoint adding back idle gives return degree one for \(V\).
This contradicts the choice of level. Hence \(\Gamma=0\).
Every period used in defining \(\Gamma\) has opposing absorption
for each player, proving the simultaneous assertion about perpetual
vectors. \hfill\(\square\)

\section{Changing a single payoff}\label{sec:bounds}

Take the family in Appendix C of the paper in the units of its table,
with \(c=\widehat c\). The only varying entries are \(1+d\), the
payoff to player 2 when 0 quits alone, and \(\lambda\), the payoff
to 2 when just 0 and 2 quit in the effective coalition. Use
\(0\le d\le1/200\) and \(\delta=1/100\).
Write \(D_*=D(\widehat c)\).

\begin{proposition}\label{prop:window}
For every \(n\ge5\),
\[
 D_*>0\quad\Longleftrightarrow\quad 0<\lambda<1+d.
\]
Inside this interval put \(\eta=\min\{1,\lambda\}\) and
\(\tau=1+d-\lambda\). Then
\[
 \min\left\{10^{-14}\eta,\frac{\tau}{1.01+2\cdot10^6\tau}\right\}
 \le D_* \le
 \min\left\{\lambda,\frac1{201},\frac{\tau}{1.01+\tau}\right\}.
\]
As \(\tau\downarrow0\), \(D_*/\tau\to100/101\) uniformly in \(n\).
Outside the interval the players can use one periodic profile at
each accuracy for all perpetual payoff vectors.
\end{proposition}

\begin{proof}
For \(\lambda\le0\) use Proposition~\ref{thm:positive}. If
\(\lambda\ge1+d\), let 0 and 2 quit surely at every date. Each
weakly prefers joining the other, and all rivals prefer waiting.
The lower bound inside the interval is Proposition~3 of the paper.

At every date let 0 quit surely, let 2 quit with
probability \(q=1/(1+\delta+\tau)\), and let everyone else wait.
Player 2 gains \(q\tau\) by waiting. Player 0 receives \(q(1+\delta)\)
and can get 1 by waiting forever. A plan to stop at any finite date
pays 1 if 2 goes earlier and \(q(1+\delta)\) conditional on reaching
that date. Hence 0's gain is \(1-q(1+\delta)=q\tau\). The others prefer
to wait.

For the other upper bound, let 3 quit at stationary rate \(200/201\)
and 1 at rate \(\nu>0\), with everyone else waiting. As \(\nu\to0\)
the gains for every player other than 3 converge to those against 3
alone. Indeed, for each such player, prescribed and deviating payoffs
change by at most a constant times \(\nu\), uniformly over stopping
plans, by coupling until the first planned quit of 3. Against 3 alone,
0 and 2 each gain \(1/201\) by quitting immediately, and the other
rivals have no gain. Player 3 can earn at most zero since an earlier
exit of 1 pays \(-1\), and the prescribed payoff tends to zero.
Both upper bounds use two recurring participants. For the remaining
bound, use the periods with at least two participants obtained at
\(\lambda=0\) in Proposition~\ref{thm:positive}. Raising the tie payoff
to \(\lambda\) increases every prescribed and deviating payoff by
an amount in \([0,\lambda]\). Thus the worst gain increases by at
most \(\lambda\).

For small positive \(\tau\), \(\eta\) stays bounded away from zero.
Dividing the lower and upper bounds by \(\tau\) and passing to the
limit gives the claimed ratio. Neither bound depends on \(n\).
\end{proof}

\subsection*{Three comparisons using the same table}

\begin{itemize}
\item Fix \(d=1/200\) and change only the entry \(\lambda\) in the row
\(T=\{2\}\) on the right. At \(\lambda=0\) Proposition~\ref{thm:positive}
gives existence. At \(\lambda=1\) the regret infimum is positive.
At \(\lambda=1.005\) a sure joint exit by 0 and 2 is exactly subgame
perfect. All other entries, including the perpetual vector, stay fixed.

\item Near the lower endpoint, for \(0<\lambda\le1/2\) the bounds in
Proposition~\ref{prop:window} give
\(10^{-14}\lambda\le D_*\le\lambda\). Thus the infimum vanishes
at linear order there as well.

\item Fix \(\lambda=1\) instead and change only \(D=1+d\), the receipt of 2
when 0 quits alone. At \(D=1\) a sure joint exit by 0 and 2 works.
For \(1<D\le1.005\) existence fails and
\(D_*/(D-1)\to100/101\) as \(D\downarrow1\).
\end{itemize}

\subsection*{An exact equilibrium far below the interval}
Use \(b_2=1+d\) here for the receipt when 0 quits alone,
as in Appendix C of the paper. Write \(m\) for the probability
that at least one rival of 0 quits on any given date.

For \(\lambda\le-19\) the equilibrium probabilities are explicit
up to the solution of one scalar equation.
Let \(0<h\le1/21\), \(v=h/(1-h)\) and set stationary probabilities
\[
 p_0=h,\qquad p_2=\frac{19v+h}{1+h},\qquad
 p_3=1-\frac{1}{101(1-p_2)},\qquad p_1=p_4=0 .
\]
Here \(0<p_2\le419/440\) and \(3/4<p_3<1\). Each player faces
eventual opposing absorption. Additional players always wait.
In a stationary profile any planned
stop pays a convex combination of the quit score and the conditional
receipt from waiting for an opposing exit. It suffices to compare these.

For 0 both scores are 1 since \(m=100/101\). For 3 both are \(h\)
by the choice of \(p_2\). Players 1 and 4 strictly prefer waiting,
using \(4p_3>p_2\) for 4. Player 2's return to waiting is
\[
 X(h)=\frac{h[b_2(1-p_3)+p_3]-(1-h)p_3}{h+(1-h)p_3}.
\]
The quit score equals \(X(h)\) exactly when \(\lambda=b_2+X(h)/v\).
This continuous expression tends to \(-\infty\) as \(h\downarrow0\),
since \(X(h)\to-1\). At \(h=1/21\) it exceeds \(-19\) since
\(X(h)>-1\) and \(b_2\ge1\). Thus every \(\lambda\le-19\) is attained.

\section*{Use of AI tools}
\noindent
I used OpenAI Codex to develop and draft proofs and counterexamples, write and run computational checks, review the literature, and draft and typeset this paper and its supplement. Separate Codex sessions also examined the arguments for mathematical errors. I used Anthropic's Claude for exploratory calculations and literature searches. I take responsibility for the contents of both documents.